\documentclass[utf8]{article} 

\usepackage{arxiv}

\usepackage[utf8]{inputenc} 
\usepackage[T1]{fontenc}    
\usepackage{hyperref}       
\usepackage{url}            
\usepackage{booktabs}       
\usepackage{amsfonts}       
\usepackage{nicefrac}       
\usepackage{microtype}      
\usepackage{lipsum}		
\usepackage{graphicx}
\usepackage{natbib}
\usepackage{doi}
\usepackage{amsmath}

\usepackage{url,hyperref,lineno,microtype,subcaption}
\usepackage[onehalfspacing]{setspace}
\usepackage[authormarkup=superscript]{changes}
\definechangesauthor[name=Valerio, color=blue]{VC}
\definechangesauthor[name=Taddei, color=red]{ST}
\definechangesauthor[name=brandini, color=purple]{CB}

\newcommand{\atmds}{MARIA}
\newcommand{\atmdslong}{MOLOCH-based Atmospheric Reanalysis for Italy At high-resolution}
\newcommand{\wavds}{WILMA}
\newcommand{\wavdslong}{WW3-based Italian Limited-area Marine re-Analysis}

\newif\ifuniqueAffiliation
\uniqueAffiliationtrue

\ifuniqueAffiliation 
\author{ \href{Valerio Capecchi}{Valerio Capecchi} \\
	LaMMA - Laboratorio di Meteorologia e Modellistica Ambientale per lo sviluppo sostenibile\\
	via madonna del piano, 10, Sesto Fiorentino - 
	Firenze, Italia \\
	\texttt{capecchi@lamma.toscana.it} \\
	\And
	Stefano Taddei \\
	LaMMA - Laboratorio di Meteorologia e Modellistica Ambientale per lo sviluppo sostenibile\\
	via madonna del piano, 10, Sesto Fiorentino - 
	Firenze, Italia \\
	\texttt{taddei@lamma.toscana.it} \\
	 \AND
	Carlo Brandini\\
	LaMMA - Laboratorio di Meteorologia e Modellistica Ambientale per lo sviluppo sostenibile\\
	via madonna del piano, 10, Sesto Fiorentino - 
	Firenze, Italia \\
	\texttt{brandini@lamma.toscana.it} \\
}
\else
\usepackage{authblk}

\fi

\renewcommand{\shorttitle}{\textit{Turning a 50-year wave hindcast into marine climate services}}

\hypersetup{
pdftitle={Turning a 50-year wave hindcast into marine climate services},
pdfauthor={Valerio Capecchi},
}

\begin{document}
\onecolumn

\title{Turning a 50-year wave hindcast into marine climate services for the Mediterranean Sea} 

%

\maketitle

\begin{abstract}

\section*{}
Offshore renewables, shipping, coastal works in the Mediterranean Sea demand marine climate services for the planning of weather-window-dependent operations. Such activities require long, consistent wave information beyond what global reanalyses provide. We present two companion datasets: \atmds\ (\atmdslong), an atmospheric 50-year (1975--2024) hourly downscaling of ERA5 with the BOLAM and the convection-permitting MOLOCH models down to 2.5~km, and \wavds\ (\wavdslong), obtained by forcing the WAVEWATCH~III wave model with the \atmds\ winds on an unstructured mesh refined down to a few hundred meters along selected Italian coasts. \wavds\ is validated against fifteen wave buoys (1989--2023), twenty-two years of altimetry and the Copernicus Marine Mediterranean wave reanalysis used as benchmark. At the basin scale the two datasets show comparable systematic skills (slope 0.99 against 1.01 and 99th-percentile ratio 0.99 against 1.02 with respect to the altimeter), whereas in the semi-enclosed Italian basins \wavds\ removes the systematic underestimation of the benchmark: in the Adriatic and at the Ionian coast of Sicily the slope against the   buoys rises from 0.73--0.82 to 0.89--0.97. The core of the paper is the derivation and the buoy-based validation of the operational products built on the hindcast: monthly tables of accessible weather windows, waiting time and exceedance hours. The products amplify the wave-height errors, because thresholds sit in the upper tail of the distribution and persistence depends on the storm peaks: over the fifteen buoys the magnitude of the median signed relative bias of the benchmark is approximately two to four times that of \wavds, and in the Adriatic and Ionian seas the benchmark underestimates the hours above 2.5~m by 38--81\% and the waiting time for a 24-h window by 10--24\%, against less than 23\% and 8\% for \wavds\ (Venezia excepted). On the sites exposed to long fetches both datasets underestimate the hours above 2.5~m by 25--40\%. The validated products turn the hindcast into actionable information for downtime estimation and operation planning, and show that the accuracy of a climate service must be assessed on its products, rather than the variables they derive from.
\tiny
\end{abstract}

\section{Introduction}\label{sec:intro}
The Mediterranean Sea is a semi-enclosed basin where a growing number of economic activities depend on the sea state \citep{micheli2013cumulative,serri2024floating}. Floating offshore wind alone accounts for a project pipeline of several tens of gigawatts in Italian waters, concentrated in the Strait of Sicily, off Sardinia and in the Ionian Sea \citep{serri2024floating}, on top of the long-standing interest in marine renewable energy in the region \citep{soukissian2017marine}. Shipping,  cable and pipeline laying, port operations, coastal protection works and tourism share the same dependence on wind and waves. 
The LaMMA Laboratory, the official weather service of the Tuscany region (Italy), gained direct operational experience in weather-sensitive marine operations during the Costa Concordia wreck-removal activities at Giglio Island, where it provided on-site high-resolution meteorological and marine forecasting support. The operations were highly dependent on weather and sea-state conditions, and work interruptions could result in substantial economic losses (up to several tens of thousands of euros per hour, Nicholas Sloane, personal communication). 
For weather-sensitive marine operations, the key operational quantity is not the mean sea state, but the occurrence of weather windows, i.e. continuous periods during which wind speed and significant wave height remain below the operational limits of a given task, and, conversely, the waiting time before such a window becomes available. The oil and gas industry formalized the statistics of persistence of sea-state parameters decades ago \citep{graham1982persistence}. The same tools were later adopted by the marine renewable energy sector to plan the installation and maintenance of devices \citep{walker2013weather,oconnor2013weather,gintautas2017improved}, to assess the accessibility of offshore wind farms \citep{martini2017accessibility}, to rank candidate sites from an operation and maintenance perspective \citep{guanche2015global} and to benchmark  simulation models \citep{dinwoodie2015reference}. Almost all of these studies, however, concern the North Sea and the Atlantic coasts of Europe, and rely on wind and wave hindcasts with grid spacings of 10--30~km, adequate for open-ocean sites but not for the highly indented Mediterranean coastline.

Delivering this kind of information to end-users is the purpose of {climate services}, defined as the generation, provision and contextualization of climate information for decision making \citep{hewitt2012gfcs,vaughan2014climate}. Marine applications are among the most demanding ones, because the relevant variables (waves, wind, currents) are strongly local and the needs of the different sectors depend on their planning horizon, from the hours of a single lift to the decades of a design life \citep{weisse2015marine}. In Europe, the Copernicus Marine Service provides the backbone of such services through its regional reanalyses and observation products \citep{letraon2019copernicus}. The Copernicus Mediterranean wave reanalysis runs on a 1/24$^\circ$ ($\approx$4~km) grid, starts in 1985 and is forced by the global ERA5 winds \citep{ravdas2018implementation,korres2021medwaves}, and the translation of the reanalysis into operational statistics is left to downstream users.

Long-term wind and wave hindcasts of the Mediterranean Sea have a consolidated history. Global reanalyses such as ERA5 \citep{hersbach2020era5} are the natural starting point, but their 0.25$^\circ$ grid underestimates the orographically driven winds (mistral, bora, sirocco channelled through straits) that generate most of the Mediterranean sea states, which motivated regional atmospheric hindcasts at 15--30~km \citep{menendez2014seawind}. On the wave side, \citet{mentaschi2013developing,mentaschi2015performance} built and calibrated a 35-year WAVEWATCH~III (hereafter WW3) hindcast at about 10~km forced by WRF. \citet{barbariol2021wind} produced a 40-year (1980--2019) WW3 climatology at 0.05$^\circ$ forced directly by ERA5 winds, verified against satellite altimetry, and used it to document the seasonal trends of typical and extreme wave heights. \citet{elshinnawy2023changing} extended the analysis to 58 years with the UERRA high-resolution wind fields and \citet{liraloarca2022wave} presented the first basin-wide hindcast on an unstructured mesh, covering 1979--2020 with hourly outputs and a resolution refined toward the coast, validated against buoys and several altimeter satellite missions. Unstructured meshes are also used at the global scale \citep{mentaschi2023global}. The trends emerging from these datasets have been reviewed by \citet{deleo2024trends}, who found a general agreement on increasing winter extremes and decreasing summer wave heights, with a large spread among sub-basins \citep[see also][]{deleo2020detection,caloiero2022annual,pomaro2017climatology}. The works of \citet{barbariol2021wind} and \citet{liraloarca2022wave} are the closest to the present one in terms of model, domain and length of the simulation. Both, however, are driven by winds at 25--30~km resolution or by an intermediate regional downscaling, both stop at 2019--2020, and both are presented as datasets for climate analysis rather than as services: neither provides the persistence, waiting-time or exceedance statistics that operators actually use.

This paper presents two companion datasets that follow a different modelling approach, and the services built on them. The first, \atmds\ (\atmdslong), is the atmospheric component: the ERA5 reanalysis is dynamically downscaled with the hydrostatic BOLAM model over the whole Mediterranean basin and with the convection-permitting, non-hydrostatic MOLOCH model at 2.5~km grid spacing over Italy and the surrounding seas, producing hourly fields of 10-m wind and the other near-surface variables for 50 years (1975--2024). The second, \wavds\ (\wavdslong), is the marine component: the \atmds\ hourly winds force WW3 on an unstructured mesh whose resolution increases from a few kilometers offshore to a few hundred meters along selected Italian coasts (see Figure 3 in \citeauthor{vannucchi2021dynamical}, \citeyear{vannucchi2021dynamical}), providing hourly integrated wave parameters over the same 50 years. The term re-analysis is used in the dataset names for continuity with ERA5, although no observations are assimilated in the downscaling step. The atmospheric chain has already been validated over Italy for precipitation \citep{capecchi2023convection,cavalleri2024multi,giordani2025added}, and the atmosphere-to-wave chain has been validated against coastal stations and buoys in the Ligurian and Tyrrhenian seas, where the downscaling was shown to improve the representation of winds and waves especially in coastal regions \citep{vannucchi2021dynamical}. To our knowledge, \wavds\ is the longest wind--wave hindcast of the Mediterranean Sea and the only one driven by a convection-permitting atmospheric model.

This study addresses three questions. First, how accurately does \wavds, driven by the high-resolution \atmds\  winds, reproduce significant wave height at coastal and basin scales relative to the Copernicus Marine reanalysis? Second, when the same time series are transformed into threshold- and persistence-based operational products (i.e., the monthly tables of accessible windows, waiting time and exceedance hours for a prescribed threshold and operation length, see \citeauthor{noguera2010equimar}, \citeyear{noguera2010equimar} and \citeauthor{walker2013weather}, \citeyear{walker2013weather}), do their errors remain comparable to those of Hs or are they amplified? Third, in which regions and wave regimes is the resulting added value operationally relevant, and where do both datasets remain subject to important limitations? A central hypothesis tested here is that relatively modest systematic errors in the wave-height distribution can be strongly amplified when the same series are transformed into threshold- and persistence-based operational metrics.

The remainder of the paper is organized as follows: Section \ref{sec:matmet} describes the modelling chain behind \atmds\ and \wavds, the benchmark and observational datasets, the skill metrics and the definition of the products; Section \ref{sec:res} presents the validation of the wave heights against buoys and altimetry and the validation of the products against the buoys; Section \ref{sec:discuss} discusses why the products amplify the differences between the datasets, compares the results with previous work, draws the practical implications and the limits of the approach, and outlines the developments toward a complete service, from the wind to the climatology and the use cases with end-users.

\section{Material and Methods}\label{sec:matmet}
\subsection{The \atmds\ atmospheric hindcast}\label{subsec:maria}
\atmds\ is produced with the same two-step, one-way nested chain described in \citet{capecchi2023convection} and \citet{vannucchi2021dynamical}. The ERA5 global reanalysis \citep[0.25$^\circ$, hourly;][]{hersbach2020era5} provides the initial and lateral boundary conditions for BOLAM \citep{davolio2020piedmont}, a hydrostatic, primitive-equation limited-area model with parameterized convection, run at 7~km grid spacing over a domain that approximately coincides with the Med-CORDEX area. Hourly BOLAM fields feed MOLOCH \citep{malguzzi20061966,buzzi2014heavy}, a non-hydrostatic, fully compressible model with a hybrid terrain-following coordinate, run at 2.5~km grid spacing over Italy and the surrounding areas with convection treated explicitly. The key settings of both models are summarized in Table \ref{tab:setup}; further details about the experimental design can be found in \citet{capecchi2023convection}.

\begin{table}[h!]
\caption{Setup of the key characteristics of the \atmds\ hindcast, see also  \citet{capecchi2023convection}.}\label{tab:setup}
\begin{tabular}{lll}
\toprule
                            & \textbf{BOLAM}       & \textbf{MOLOCH} \\
\midrule
Grid spacing (km)           & 7                    & 2.5 \\
Number of rows and columns  & 482 and 890          & 626 and 506 \\
Number of vertical levels   & 50                   & 50 \\
Number of soil levels       & 7                    & 7  \\
Grid points                 & $\simeq$21.5 million & $\simeq$15.8 million \\
Time step (s)               & 45& 30\\
Boundary layer scheme       & \multicolumn{2}{c}{1.5-order E-$\ell$ closure \citep{zampieri2005sensitivity}} \\
Radiation scheme            & \multicolumn{2}{c}{\cite{ritter1992comprehensive} and} \\
                            & \multicolumn{2}{c}{ECMWF radiation scheme \citep{morcrette2008impact}}  \\
Microphysics scheme         & \multicolumn{2}{c}{\cite{drofa2004parameterization}} \\
Turbulence scheme           & \multicolumn{2}{c}{1.5-order E-l closure \citep{trini2020evaluation}} \\
Convection parameterization & \cite{kain2004kain}  & none \\
Initial/boundary conditions & ERA5/every 6 h      & BOLAM/hourly \\
Daily cycle                 & start 18 UTC, +30 h, 6 h spin-up & start 21 UTC, +27 h, 3 h spin-up \\
\midrule
\end{tabular}
\end{table}

We recall that no observation is assimilated: the chain is a pure dynamical downscaling of ERA5, which makes the dataset homogeneous in the modelling chain and allowed its extension back to 1975 and forward to 2024. For the years 1975-1978, the boundary conditions are taken from the ERA5 back extension to 1940 \citep{soci2024era5}; before 1979 the observing system lacks satellite data, so the quality of the driving fields, and hence of \atmds\ and \wavds, is expected to be lower than in the period validated
 here (Section~\ref{subsec:val_ron}). The 10-m wind components are stored hourly on the 2.5~km MOLOCH grid and on the 7~km BOLAM grid. The precipitation performance of the chain over Italy was assessed against the GRIPHO \citep{fantini2019climate} and ARCIS (Climatological Archive for Central-Northern Italy, see \citeauthor{pavan2019high} \citeyear{pavan2019high} for details) gridded datasets in \citet{capecchi2023convection}. The surface wind was validated against coastal and offshore stations of the Ligurian and Tyrrhenian seas in \citet{vannucchi2021dynamical}, where the downscaled winds were shown to improve on ERA5 especially in the coastal strip and in the representation of wind direction. The wind of \atmds\ is not validated here beyond the coastal and offshore stations of \citet{vannucchi2021dynamical}; a basin-scale validation against scatterometer winds is left to future work.

\subsection{The \wavds\ wave hindcast}\label{subsec:wilma}
\wavds\ is obtained by forcing WAVEWATCH~III version 6.07 \citep{ww3dg2019manual} with the \atmds\ winds. The forcing field is built, as described in \citet{vannucchi2021dynamical}: MOLOCH winds are used inside the MOLOCH domain and interpolated BOLAM winds outside, the two being blended with linear weights in a buffer about 150~km wide across the boundary of the inner domain. The computational domain spans the Mediterranean Sea from 9.8$^\circ$W, i.e. about 400~km west of the Strait of Gibraltar, to 36.2$^\circ$E and from 30.3$^\circ$N to 45.8$^\circ$N, discretized by an unstructured triangular mesh of 90\,189 nodes and 169\,597 elements. The mesh resolution (edge length) ranges from about 0.3~km to 39~km with a median of 1.6~km. It is finest (median 0.8~km) along the Tuscan and eastern Ligurian coasts, the Tuscan Archipelago and the Straits of Bonifacio and Messina, about 1~km around Sardinia and Corsica, 3~km along the other Tyrrhenian coasts, roughly 6~km along the remaining coasts of the basin (median 6~km in the Adriatic Sea) and up to 30--40~km in the deep offshore areas of the eastern Mediterranean. Bathymetry is taken from  EMODnet Digital Bathymetry (DTM 2018, EMODnet Bathymetry Consortium available online at \href{https://emodnet.eu/en/bathymetry}{https://emodnet.eu/en/bathymetry}), replaced by local surveys and nautical charts in the Tuscan and Ligurian areas for depths shallower than 100~m. A minimum depth of 4~m offshore and of 2~m at the wet coastal nodes is imposed for numerical stability. The spectral domain has 36 directions and 30 frequencies from 0.0418 to 1.1181~Hz with a 12\% increment. Wind input and dissipation follow the ST4 package \citep{ardhuin2010semiempirical,leckler2013dissipation}. The calibration of the source terms and of the numerical settings against the Tuscan and RON buoys is documented in \citet{vannucchi2021dynamical}. The model is run in 24-h segments, each restarted from the final state of the previous one, so that the 50-year series is continuous; only the hourly wind is prescribed, without currents or water levels. The integrated parameters (significant wave height $H_s$, mean periods, peak frequency, mean and peak directions) are stored hourly at every node together with the forcing wind components, so that wind and wave products can be derived from the same files. Directional spectra are stored hourly at 2048 selected points. A summary of the key feature of the WILMA hindcast is provided in Table \ref{tab:setupww3}.

\begin{table}[h!]
\caption{Setup of the key characteristics of the \wavds\ hindcast, see also \citet{vannucchi2021dynamical}.}
\label{tab:setupww3}
\begin{center}
\begin{tabular}{ll}
\toprule
 & {\textbf{WW3}} \\
\midrule
Mesh & {unstructured, 90\,189 nodes, 169\,597 triangles; edge length 0.3--39 km, median 1.6 km} \\
Domain & {9.8$^\circ$W--36.2$^\circ$E, 30.3$^\circ$N--45.8$^\circ$N} \\
Spectrum & {36 directions $\times$ 30 frequencies} \\
Physics & {ST4 input/dissipation, DIA (NL1), JONSWAP bottom friction (BT1)} \\
Propagation & explicit first-order N scheme\\
Forcing & {\atmds\ 10-m winds, hourly} \\
        & (MOLOCH 2.5 km grid spacing inside the Italian domain and \\
        & {BOLAM 7 km grid spacing outside the Italian domain)} \\
\hline
\end{tabular}
\end{center}
\end{table}

\subsection{The CMEMS-WAV wave reanalysis}\label{subsec:cmems}
As a basin-scale benchmark we use the Copernicus Marine Service Mediterranean Sea Waves Reanalysis \citep[product MEDSEA\_MULTIYEAR\_WAV\_006\_012;][]{korres2021medwaves,ravdas2018implementation}, hereafter CMEMS-WAV. It is produced by the Hellenic Centre for Marine Research with the WAM~4.6.2 model on a regular 1/24$^\circ$ ($\approx$4.2~km) grid nested in a 1/6$^\circ$ North Atlantic grid, forced by the hourly ERA5 10-m winds and by the daily surface currents of the Mediterranean physical reanalysis. It assimilates along-track altimeter significant wave heights. Hourly fields of integrated wave parameters are available from January 1985 to the delayed present. CMEMS-WAV is a natural reference because it shares with \wavds\ the large-scale forcing (ERA5) and the period, and because it is the operational standard against which Mediterranean wave products are routinely compared \citep{ameer2026comparative}. Three limitations must be kept in mind when interpreting the comparison: because both systems rely on ERA5 forcing, their comparison removes differences associated with the choice of the parent global reanalysis. However, \wavds\ and CMEMS-WAV also differ in atmospheric forcing resolution, wave model, spatial discretization, bathymetry, boundary treatment and data assimilation. The comparison therefore evaluates the two modelling chains rather than isolating the effect of dynamical downscaling alone. Further, the assimilation of altimeter data constrains the open-sea data of CMEMS-WAV toward the observations; and the series starts in 1985, so the first ten years of \wavds\ cannot be benchmarked. Hourly series were extracted at the nearest sea cell of each site of validation.

\subsection{Observations}\label{subsec:obs}
The ground truth for the significant wave height ($H_s$) is the Italian National Wave Buoy Network (Rete Ondametrica Nazionale, RON) operated by ISPRA since July 1989 \citep{bencivenga2012ron}, whose data are distributed openly through the ISPRA data dissemination platform as monthly files of half-hourly spectral parameters (significant wave height, mean and peak period, mean direction). Fifteen stations with at least eight years of data were used (in Supplementary materials, not available here). They sample all the Italian basins (Ligurian, Tyrrhenian, Sardinian and Sicily Channel, Ionian, Adriatic) and are moored in 50--100~m depth within a few kilometers of the coast. Half-hourly observations were averaged to hourly values and matched to the model hours. The longest common periods (1989--2023 for Alghero, Crotone, La Spezia, Mazara del Vallo, Monopoli and Ponza) comprise more than 100\,000 hourly pairs per station. Some stations were relocated when the network was renewed (Civitavecchia, Venezia, Cagliari) and the most recent position was used. \wavds\ values were taken at the mesh node closest to the buoy after discarding, among the eight nearest nodes within 6~km, those lying on the shallow coastal boundary of the mesh where $H_s$ is depth-limited; the selected nodes are in the range 0.3--3.9~km from the buoys.

For the basin-scale validation we use the Copernicus Marine multi-year along-track significant wave height product \citep[WAVE\_GLO\_PHY\_SWH\_L3\_MY\_014\_005;][]{dodet2020seastate}, derived from the ESA Sea State Climate Change Initiative. It merges twelve altimeter missions (TOPEX, ERS-1/2, Jason-1/2/3, Envisat, SARAL/AltiKa, CryoSat-2, Sentinel-3A/B and Sentinel-6A) from August 1991 to December 2023 into 1-Hz along-track records (about 7~km spacing). Each record carries an uncertainty estimate and the distance to the nearest coast. The data extraction and collocation follow the procedure adopted for the validation of the Mediterranean reanalysis \citep{ravdas2018implementation}, with one difference between the two datasets. Each altimeter 1-Hz sample has its own position and time. \wavds\ is interpolated to both: linearly within the triangle of the unstructured mesh that contains the sample, and linearly in time between the two hourly fields that contain the sample time. CMEMS-WAV is not interpolated. Its hourly fields were first extracted from the native 1/24$^\circ$ grid at the sea points of a regular 0.25$^\circ$ grid covering the Mediterranean, taking at each node the value of the nearest native cell, and each sample is then paired with the value of the nearest 0.25$^\circ$ node at the nearest hour. Samples closer than 20~km to the coast, where the altimeter footprint is contaminated by land \citep{passaro2014validation}, are discarded. The model–observation pairs are then averaged within 0.5$^\circ$ cells, with one pair retained per satellite overpass: all 1-Hz samples from the same mission falling within the same cell during the same hour are averaged into a single observation–model pair. This reduces the strong along-track correlation among consecutive samples and prevents the effective sample size from being artificially inflated by the 1-Hz sampling frequency. The statistics are computed over 2002--2023, the period of the missions with the lowest and most homogeneous errors. The validation of the Sea State CCI record against buoys shows a decrease of the error metrics from the oldest to the most recent missions, with ERS-1 as the only mission with a negative bias \citep{dodet2020seastate}. The early missions require ad-hoc corrections of known instrumental drifts, such as the degradation of the TOPEX side-A altimeter and the ERS-1/2 tracking losses \citep{queffeulou2004longterm,ribal2019altimeter}, and for these reasons the third version of the Sea State CCI record, the one with a complete and consistent retracking of all missions, is restricted to Envisat, Jason-1/2/3, CryoSat-2, SARAL and Sentinel-3 from 2002 onwards \citep{piolle2022seastatecci}. The metrics of Section \ref{subs:val} are computed on the 0.5$^\circ$ cells, to map the spatial distribution of the errors, and over the eight sub-regions adapted from the Mediterranean Monitoring and Forecasting Centre (Alboran, South-West, North-West, Tyrrhenian, Adriatic, Ionian, Aegean and Levantine; Figure~\ref{fig:map} and in Supplementary materials not available here.

Two caveats apply: (i) altimetry is independent of \wavds\ but not of CMEMS-WAV, which assimilates these very observations, so that the comparison is by construction favorable to the benchmark in the open sea, and (ii) the sampling, one pass over a given cell every few days, makes the altimeter suitable for the validation of the mean and of the upper percentiles of $H_s$ and of their spatial distribution, not of the hourly variability nor of the persistence statistics on which the products of Section \ref{subs:prod} rely.

\subsection{Validation metrics}\label{subs:val}
For each validation point the hourly pairs $(o_i, m_i)$, $i=1,\dots,N$, of observed ($o_i$) and modeled ($m_i$) $H_s$ values, with means $\bar{o}$ and $\bar{m}$, are summarized by the following metrics:
\begin{equation}
\label{eq:metrics}
\begin{aligned}
\mathrm{bias} &= \frac{1}{N}\sum_{i=1}^{N} (m_i - o_i), \\
\mathrm{RMSE} &= \sqrt{\frac{1}{N}\sum_{i=1}^{N} (m_i - o_i)^2}, \\
\mathrm{SI} &= \frac{\mathrm{RMSE}}{\bar{o}}, \\
r &= \frac{\sum_{i=1}^{N} (o_i - \bar{o})(m_i - \bar{m})}
{\sqrt{\sum_{i=1}^{N} (o_i - \bar{o})^2 \sum_{i=1}^{N} (m_i - \bar{m})^2}}, \\
\beta &= \frac{\sum_{i=1}^{N} o_i\,m_i}{\sum_{i=1}^{N} o_i^2}, \\
\rho_{99} &= \frac{P_{99}(m)}{P_{99}(o)}.
\end{aligned}
\end{equation}
  i.e. the bias, the root-mean-square error $\mathrm{RMSE}$, the scatter index $\mathrm{SI}$, the Pearson correlation $r$, the slope $\beta$ of the
  best-fit line through the origin, which measures the systematic over- or under-estimation independently of the scatter, and the ratio $\rho_{99}$ of the 99th percentiles, which
  summarizes the skill in the upper tail of the distribution on which the products of Section \ref{subs:prod} depend. The whole distributions are also compared through quantile--quantile plots of the   1st to 99.99th percentiles.

\subsection{Definition of the climate-service products}\label{subs:prod}
The products are the site-accessibility statistics of the EquiMar protocol \citep{noguera2010equimar}, in the form used by \citet{walker2013weather} and \citet{oconnor2013weather}. Three choices of the user define a product: the site, an operational threshold $X_c$ on an hourly variable $X(t)$ (here $H_s$, but the same applies to the wind speed) and the duration $D$, in hours, of the operation that must be carried out without interruption.

A {weather window} of length $\tau$ is a maximal time range of consecutive hours in which
\begin{equation}
X(t) < X_c ,
\label{eq:window}
\end{equation}
$\forall\ t<\tau$; it is {accessible} for the operation if $\tau \ge D$. For each calendar month $M$, of conventional length $D_M = 730.5$~h, the {weather-window table} reports four quantities, each averaged over the $N_y$ years of the series:
\begin{itemize}
\item the number of accessible windows
\begin{equation}
N_{ac}(M; X_c, D) = \text{number of windows with } \tau \ge D \text{ that overlap month } M ,
\label{eq:nac}
\end{equation}
where a window spanning two months is counted in both;
\item their mean length $\tau_{ac}$;
\item the {access hours} $A_M = N_{ac}\,\tau_{ac}$, i.e. the hours of the month that lie inside accessible windows;
\item the {waiting time}
\begin{equation}
N_{wa}(M; X_c, D) = \min\!\left( \frac{D_M - A_M}{N_{ac}},\; D_M \right),
\label{eq:nwa}
\end{equation}
i.e. the non-accessible hours of the month shared among its accessible windows, which is the mean wait on weather between two consecutive opportunities \citep[Equation~16 in][]{walker2013weather}; when no accessible window occurs the waiting time is the whole month.
\end{itemize}
The {exceedance table}, which does not depend on $D$, reports for each calendar month the mean number of hours in which a threshold $X_e$ is reached or exceeded,
\begin{equation}
E_M(X_e) = \frac{1}{N_y} \sum_{y=1}^{N_y} \sum_{t \in M_y} \mathbf{1}\left[X(t) \ge X_e\right],
\label{eq:exceed}
\end{equation}
where $\mathbf{1}$ is the indicator function equal to 1 when the condition in the square brackets is true and 0 otherwise and $M_y$ is month $M$ of year $y$.

The climate service delivers the weather-window and exceedance tables for any node of the \wavds\ mesh over the full record ($N_y = 50$, i.e. about 36\,500 hours per calendar month), for thresholds and durations chosen by the user. In the validation of Section \ref{subsec:val_ope_pro}, instead, the tables are computed over the years in which a buoy record is available, from 8 to 35 depending on the station (in Supplementary materials not available here). The buoy, \wavds\ and CMEMS-WAV hourly series are restricted to the common period, gaps of up to 3~h in the buoy record are linearly interpolated, and the hours still missing in any of the buoy series are masked in all of them, so that the three tables are counted over exactly the same hours (a window cut by a gap counts as two shorter windows in the three series alike).
The product error is the relative bias of the annual mean, i.e. the relative difference
between the modelled and the observed climatological tables summed over the twelve
calendar months,
\begin{equation}
\varepsilon_X = \frac{\sum_{M=1}^{12} \bar X^{\mathrm{mod}}_M - \sum_{M=1}^{12} \bar
X^{\mathrm{obs}}_M}{\sum_{M=1}^{12} \bar X^{\mathrm{obs}}_M},
\label{eq:prod_err}
\end{equation}
where $\bar X_M$ is the entry of the table for month $M$ (Equations~\ref{eq:nac}, \ref{eq:nwa} or \ref{eq:exceed}), averaged over the years of the common period, and $X$ stands for $N_{ac}$, $N_{wa}$ or $E_M$. The results presented in Tables~\ref{tab:windows15}-\ref{tab:windows25} and in Supplementary materials (not available here) are all of this kind, for $D = 24$~h and thresholds of 1.5 and 2.5~m. However, to test whether the error amplification depends on the duration $D$, we also report in the Supplementary materials (not available here) the relative errors for $D = 12$~h and $D = 48$~h (we highlight the fact that the exceedance hours do not depend on $D$).

\section{Results}\label{sec:res}
\subsection{Validation against the RON buoys}\label{subsec:val_ron}
\begin{figure}[h!]
\begin{center}
\includegraphics[width=0.9\textwidth]{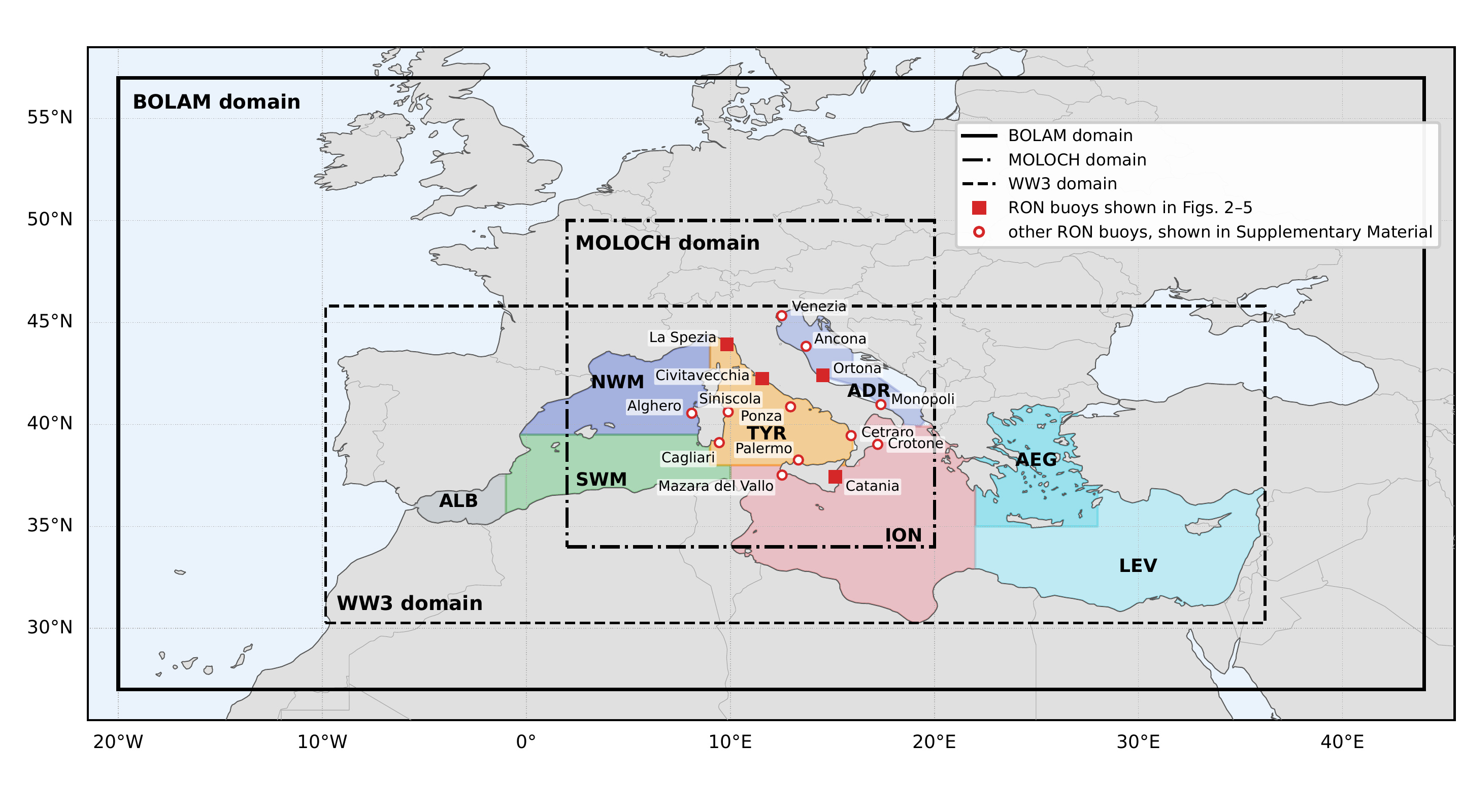}
\end{center}
\caption{Study area and datasets. Solid rectangle: domain of the BOLAM model; dash-dotted rectangle: domain of the MOLOCH
  model; dashed rectangle: domain of the WW3 unstructured mesh. Colored areas: the eight sub-regions used for the validation against altimetry. Red symbols: the 15 ISPRA RON wave buoys (most recent mooring position); filled squares mark the four buoys  of Figures~\ref{fig:laspezia}--\ref{fig:ortona}, open circles the buoys shown in Supplementary materials (not available here).}\label{fig:map}
\end{figure}

\begin{figure}[h!]
\centering
\begin{minipage}{\textwidth}\centering
\includegraphics[width=0.44\textwidth]{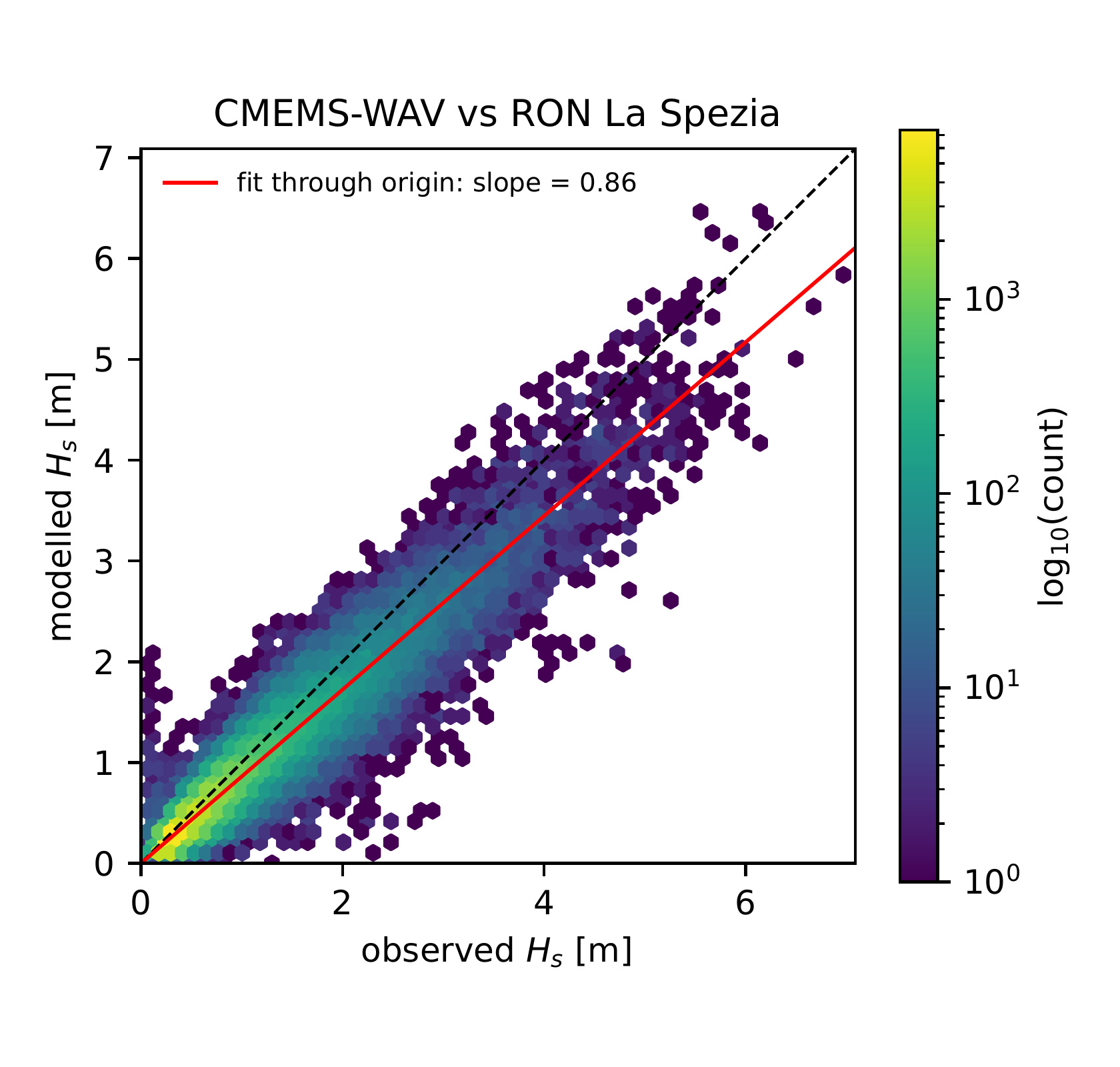}\hspace{0.03\textwidth}%
\includegraphics[width=0.44\textwidth]{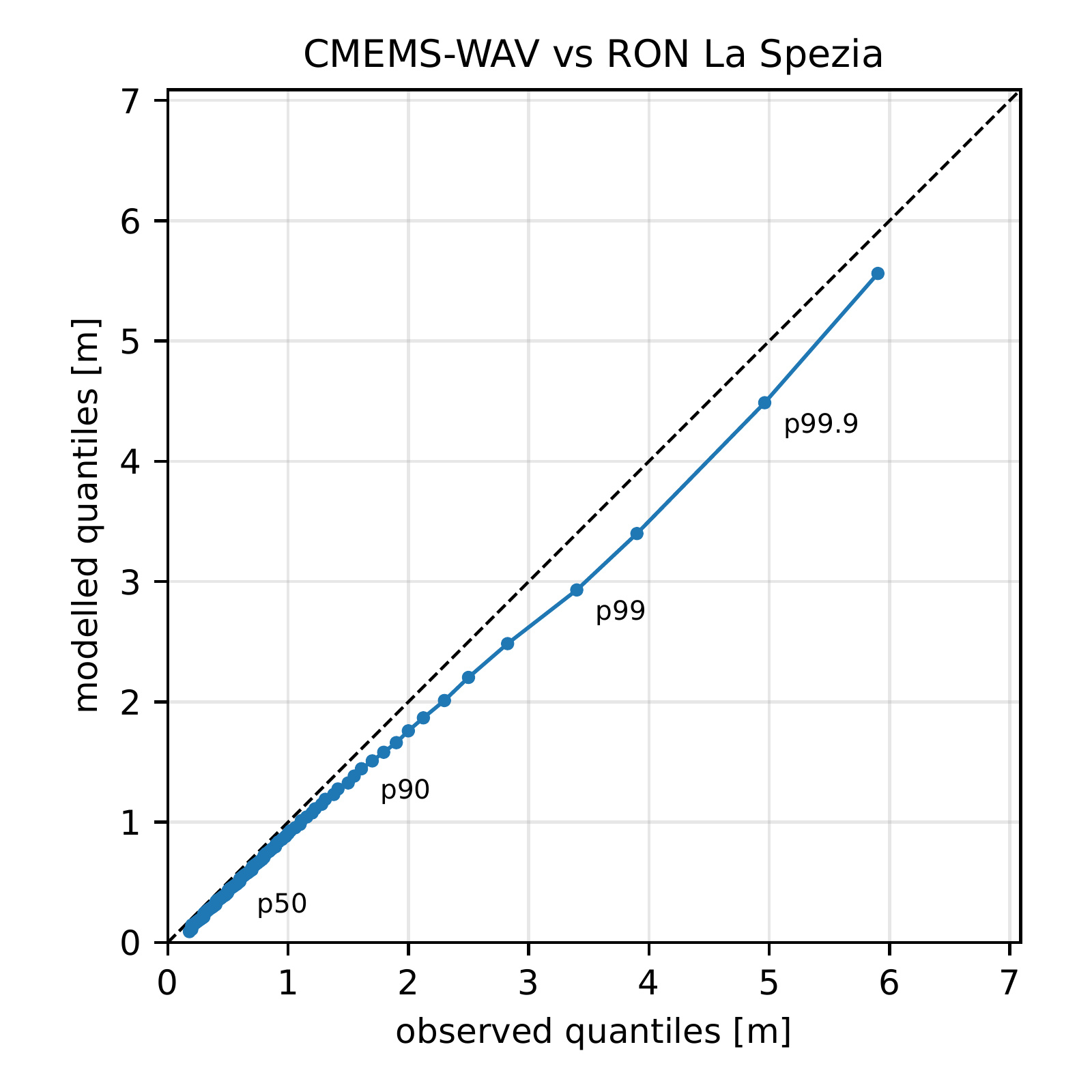}\\[-1mm]
{\small\textbf{(A)} CMEMS-WAV}
\end{minipage}\\[3mm]
\begin{minipage}{\textwidth}\centering
\includegraphics[width=0.44\textwidth]{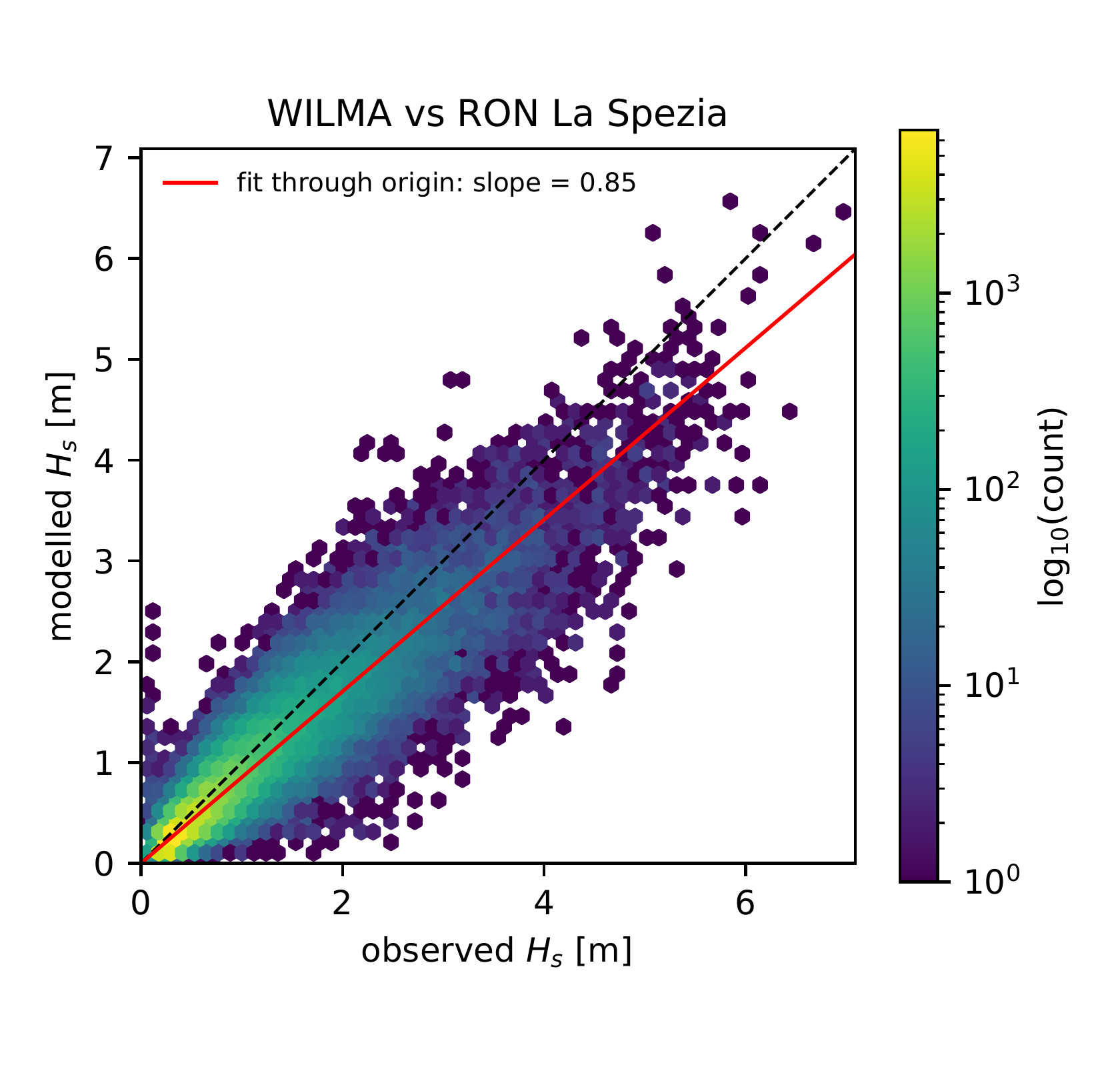}\hspace{0.03\textwidth}%
\includegraphics[width=0.44\textwidth]{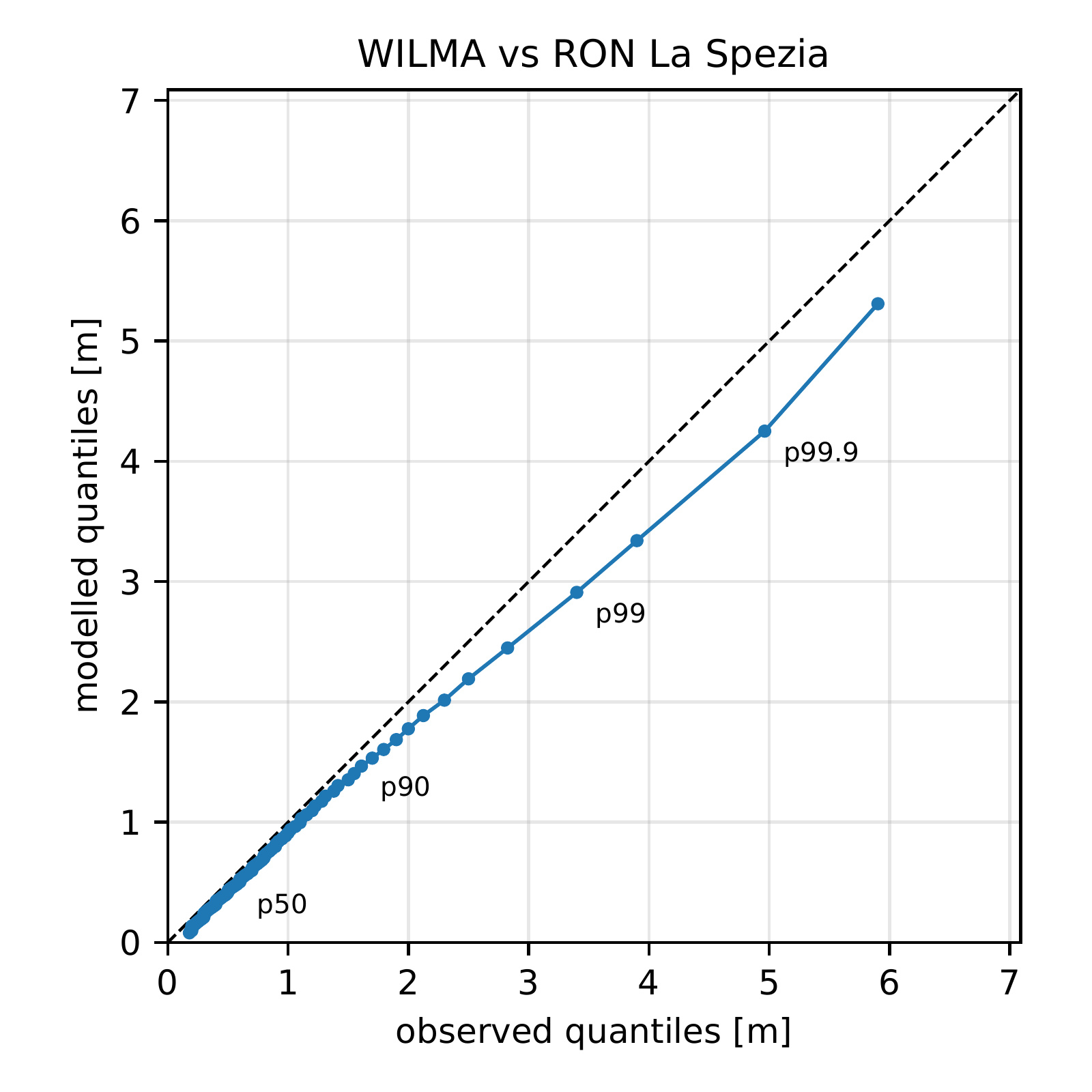}\\[-1mm]
{\small\textbf{(B)} \wavds}
\end{minipage}
\caption{RON buoy of La Spezia (Ligurian Sea), 1989--2023: density scatter plot (left; colors give the number of hourly pairs per hexagonal bin on a log scale, dashed line 1:1, red line best fit through the origin) and quantile--quantile plot (right; 1st to 99.99th percentiles, selected percentiles labelled) of hourly $H_s$ against the buoy for \textbf{(A)} CMEMS-WAV and \textbf{(B)} \wavds.}\label{fig:laspezia}
\end{figure}

\begin{figure}[h!]
\centering
\begin{minipage}{\textwidth}\centering
\includegraphics[width=0.44\textwidth]{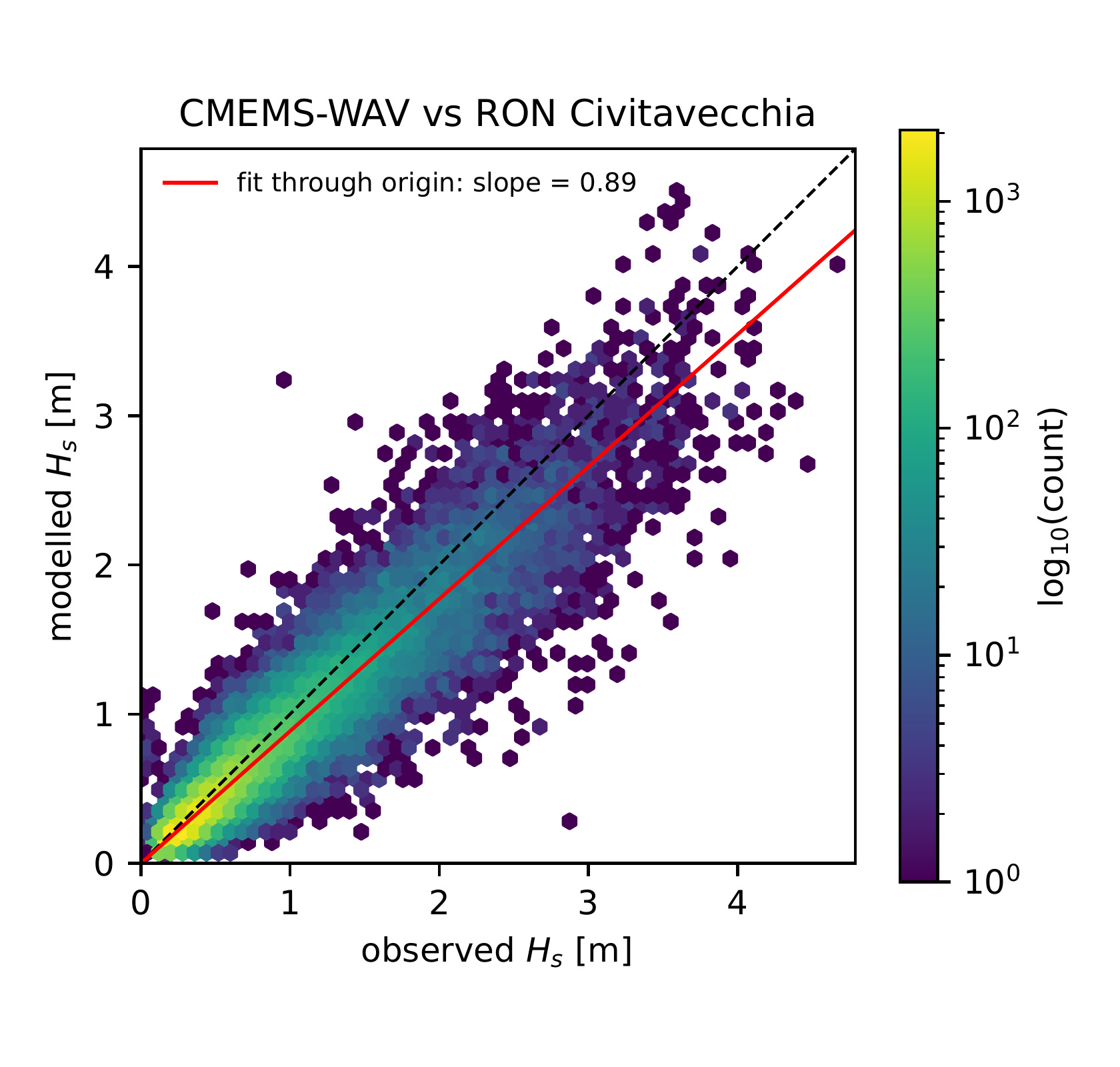}\hspace{0.03\textwidth}%
\includegraphics[width=0.44\textwidth]{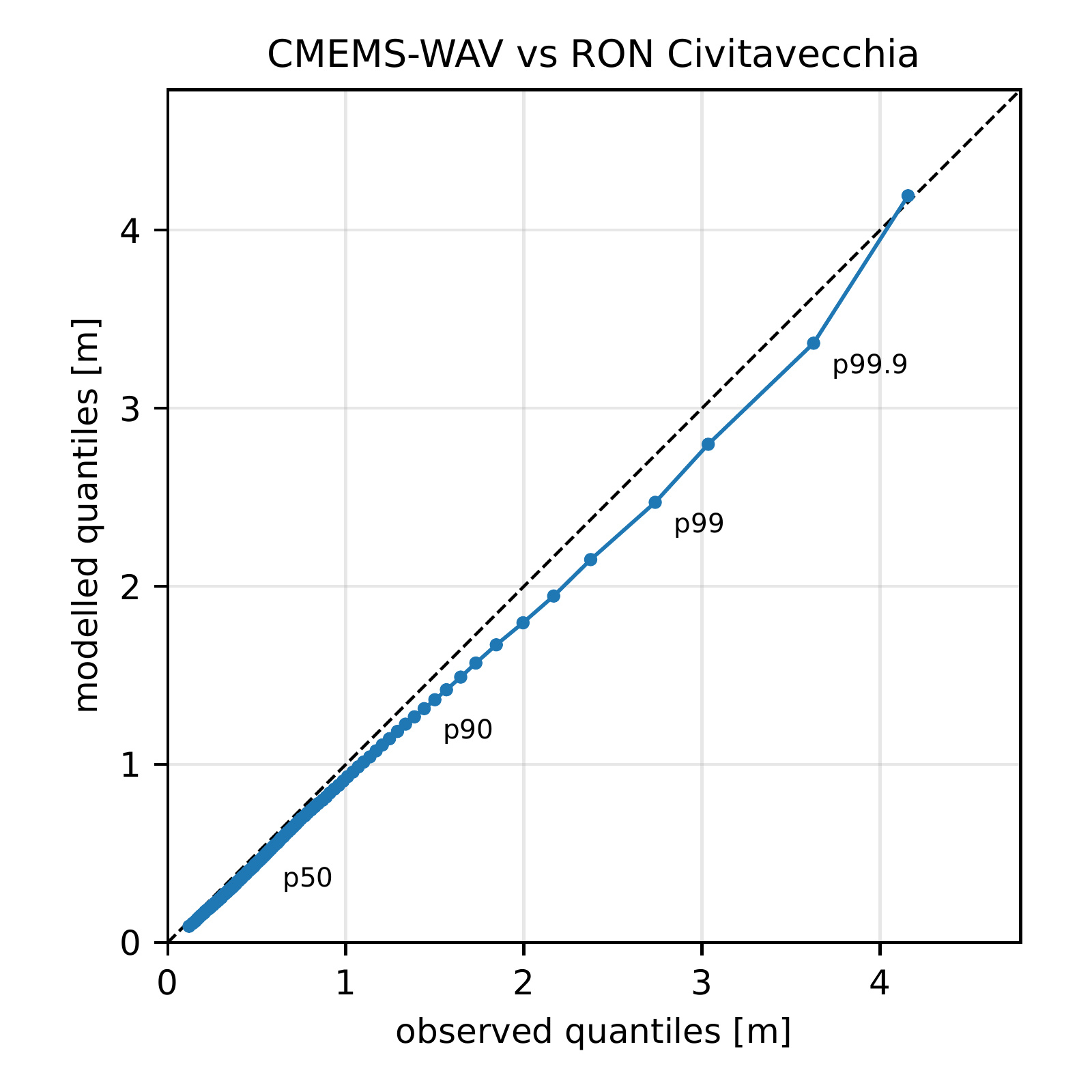}\\[-1mm]
{\small\textbf{(A)} CMEMS-WAV}
\end{minipage}\\[3mm]
\begin{minipage}{\textwidth}\centering
\includegraphics[width=0.44\textwidth]{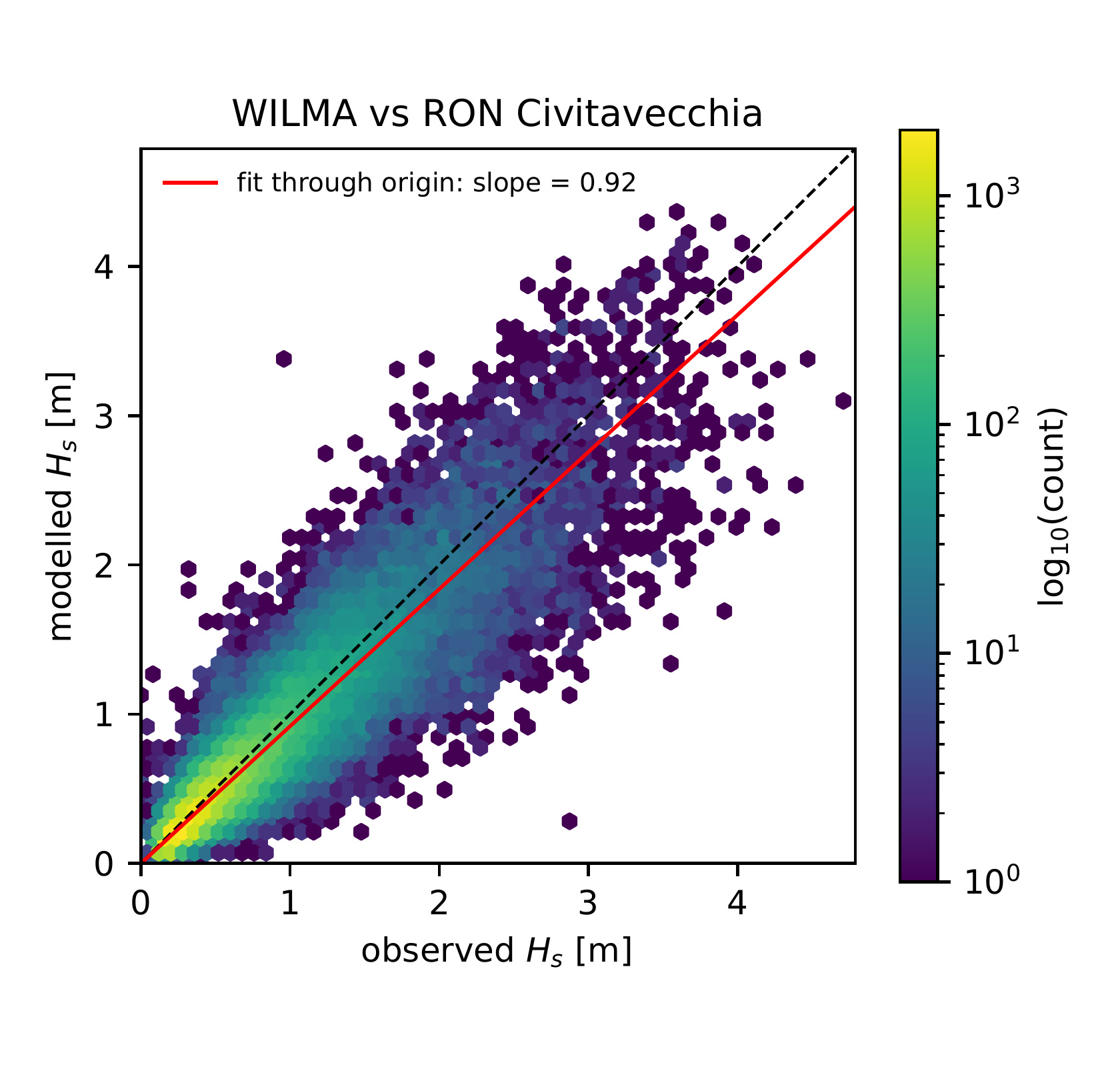}\hspace{0.03\textwidth}%
\includegraphics[width=0.44\textwidth]{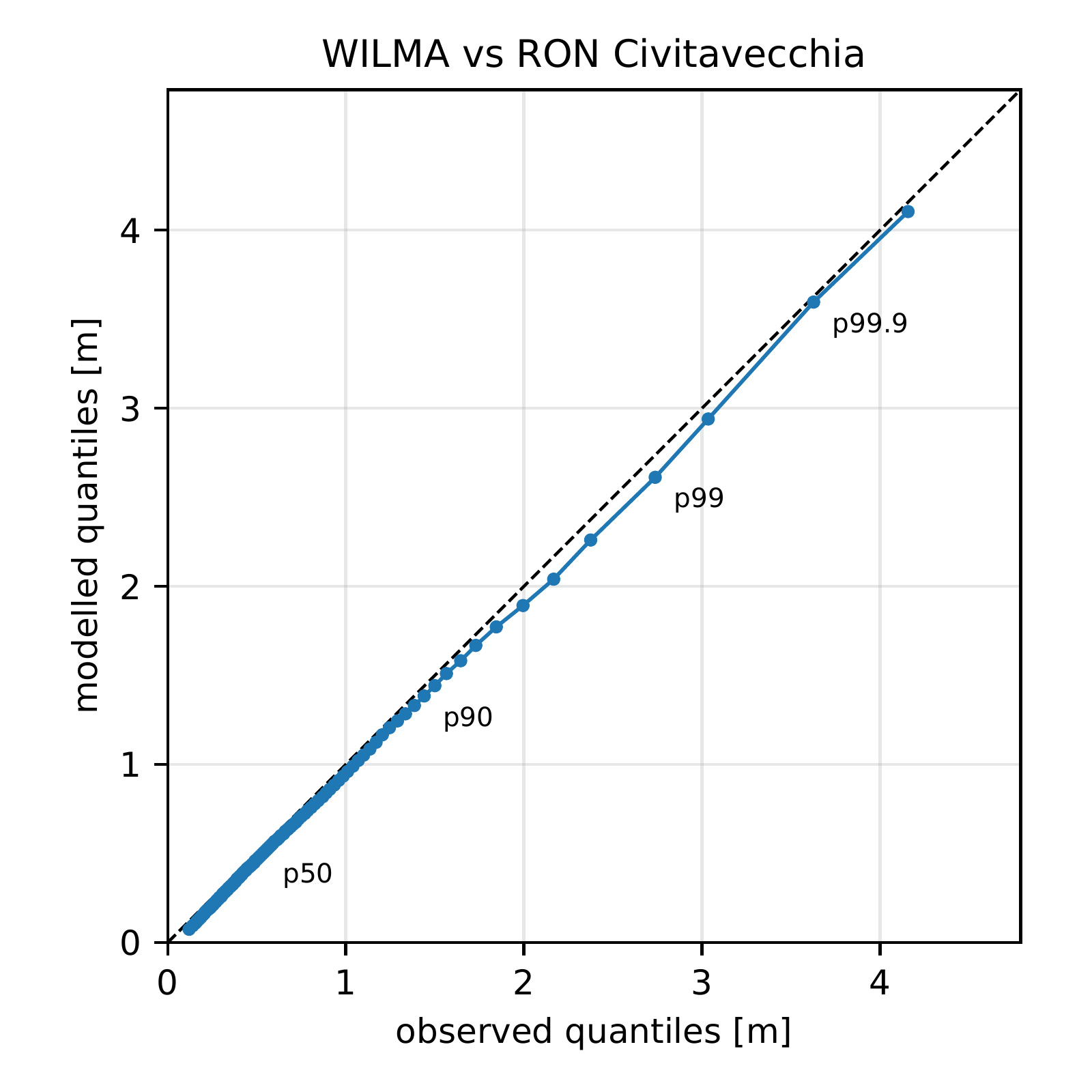}\\[-1mm]
{\small\textbf{(B)} \wavds}
\end{minipage}
\caption{RON buoy of Civitavecchia (central Tyrrhenian Sea), 2002--2014: density scatter plot (left; colors give the number of hourly pairs per hexagonal bin on a log scale, dashed line 1:1, red line best fit through the origin) and quantile--quantile plot (right; 1st to 99.99th percentiles, selected percentiles labelled) of hourly $H_s$ against the buoy for \textbf{(A)} CMEMS-WAV and \textbf{(B)} \wavds.}\label{fig:civitavecchia}
\end{figure}

\begin{figure}[h!]
\centering
\begin{minipage}{\textwidth}\centering
\includegraphics[width=0.44\textwidth]{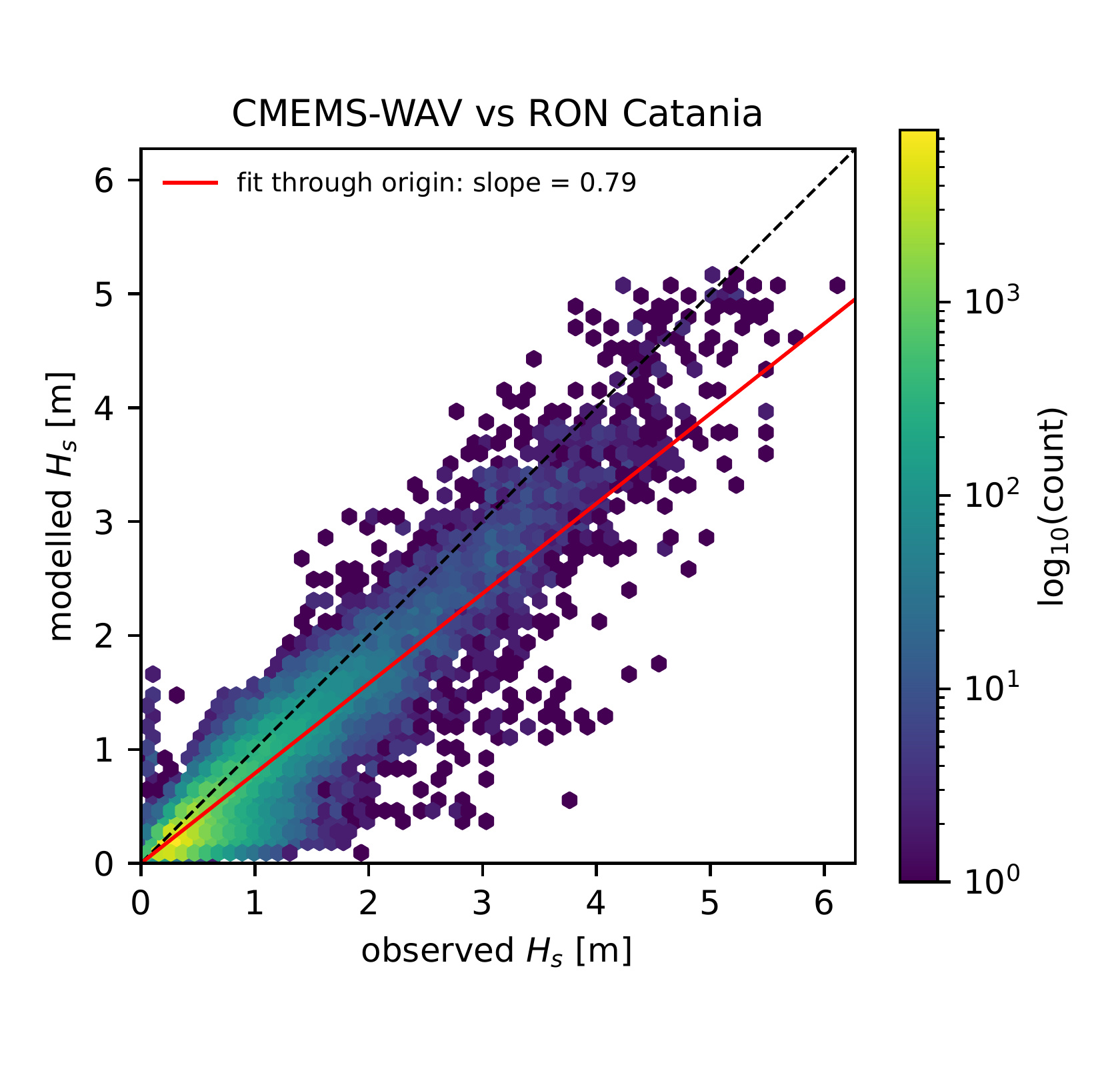}\hspace{0.03\textwidth}%
\includegraphics[width=0.44\textwidth]{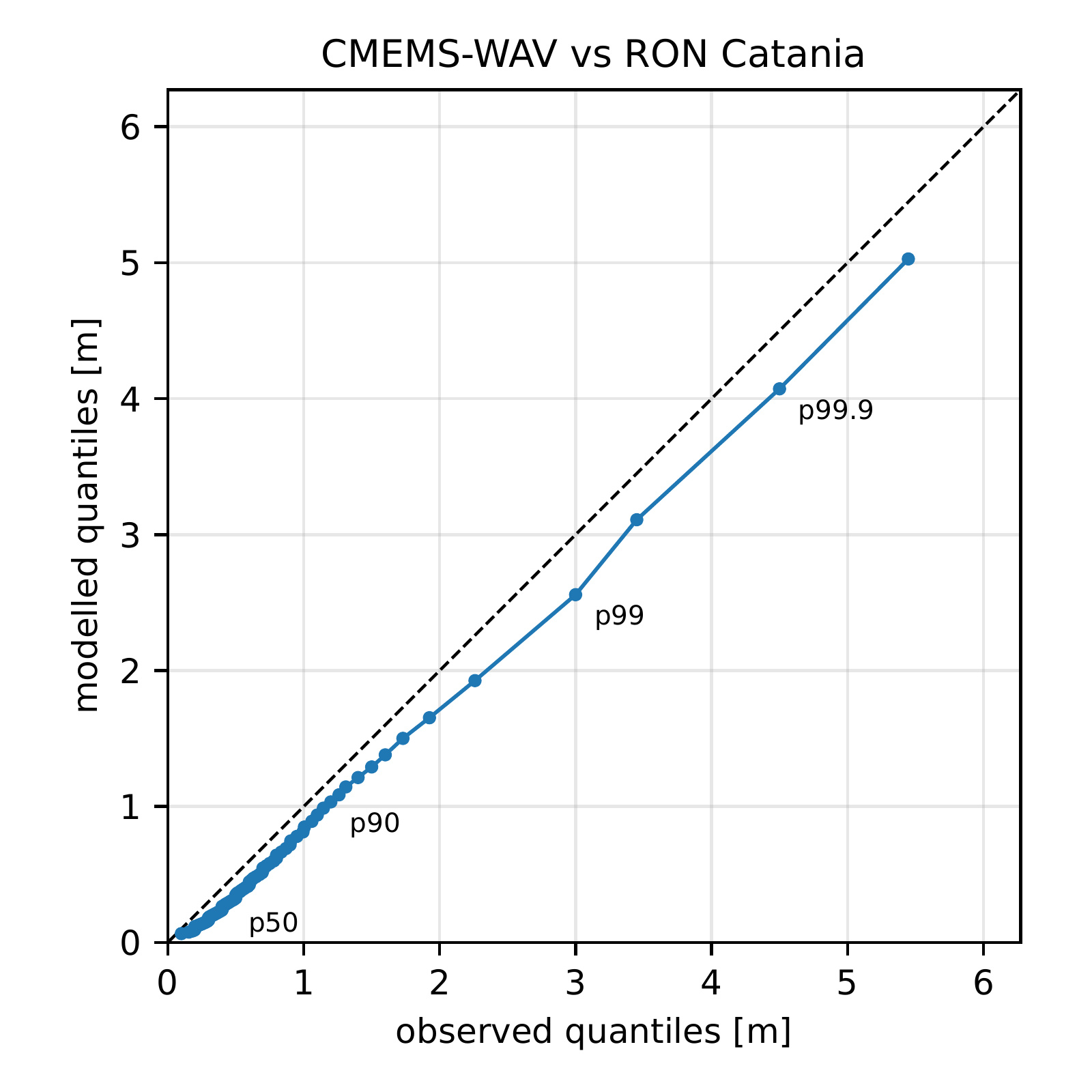}\\[-1mm]
{\small\textbf{(A)} CMEMS-WAV}
\end{minipage}\\[3mm]
\begin{minipage}{\textwidth}\centering
\includegraphics[width=0.44\textwidth]{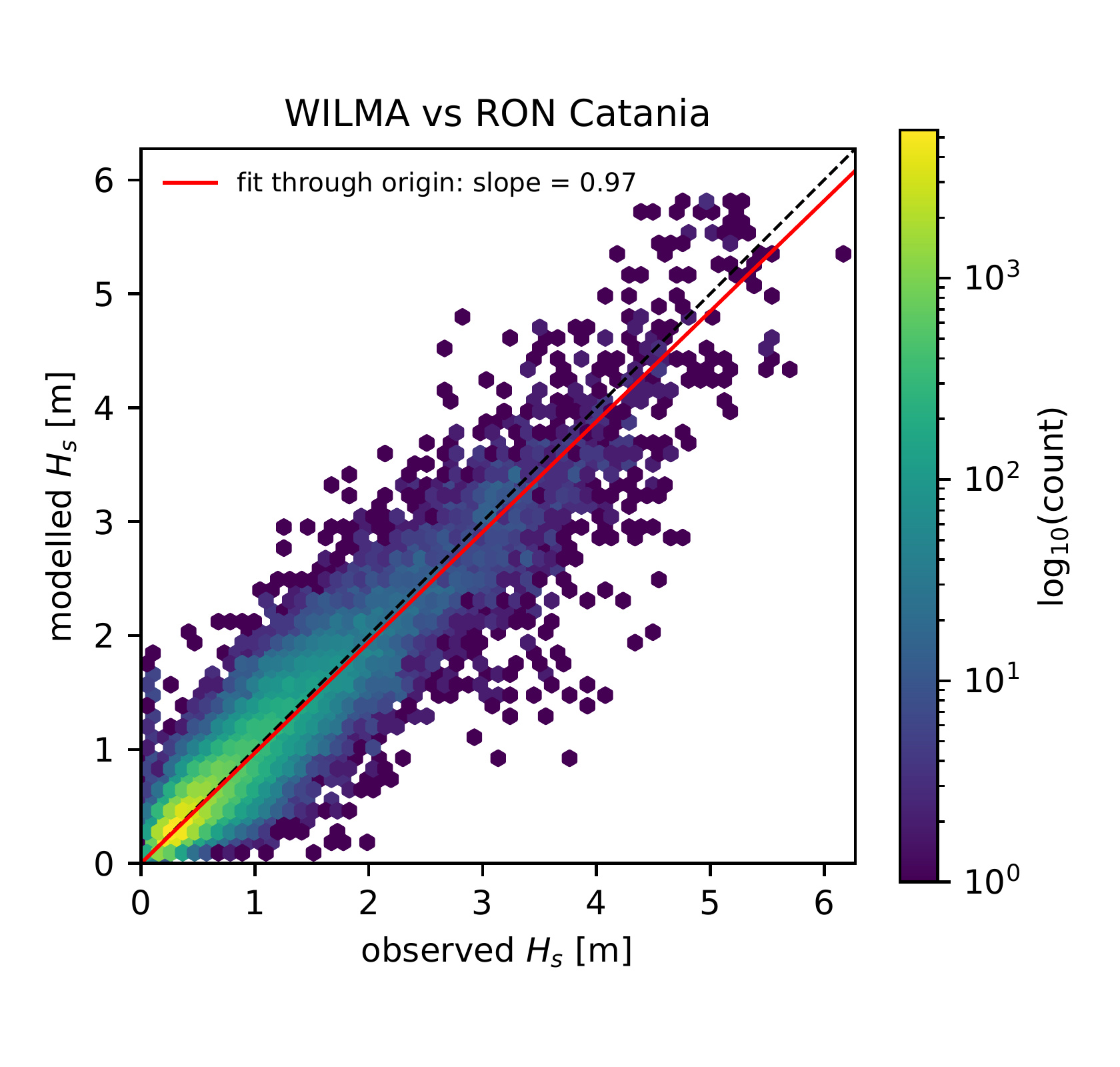}\hspace{0.03\textwidth}%
\includegraphics[width=0.44\textwidth]{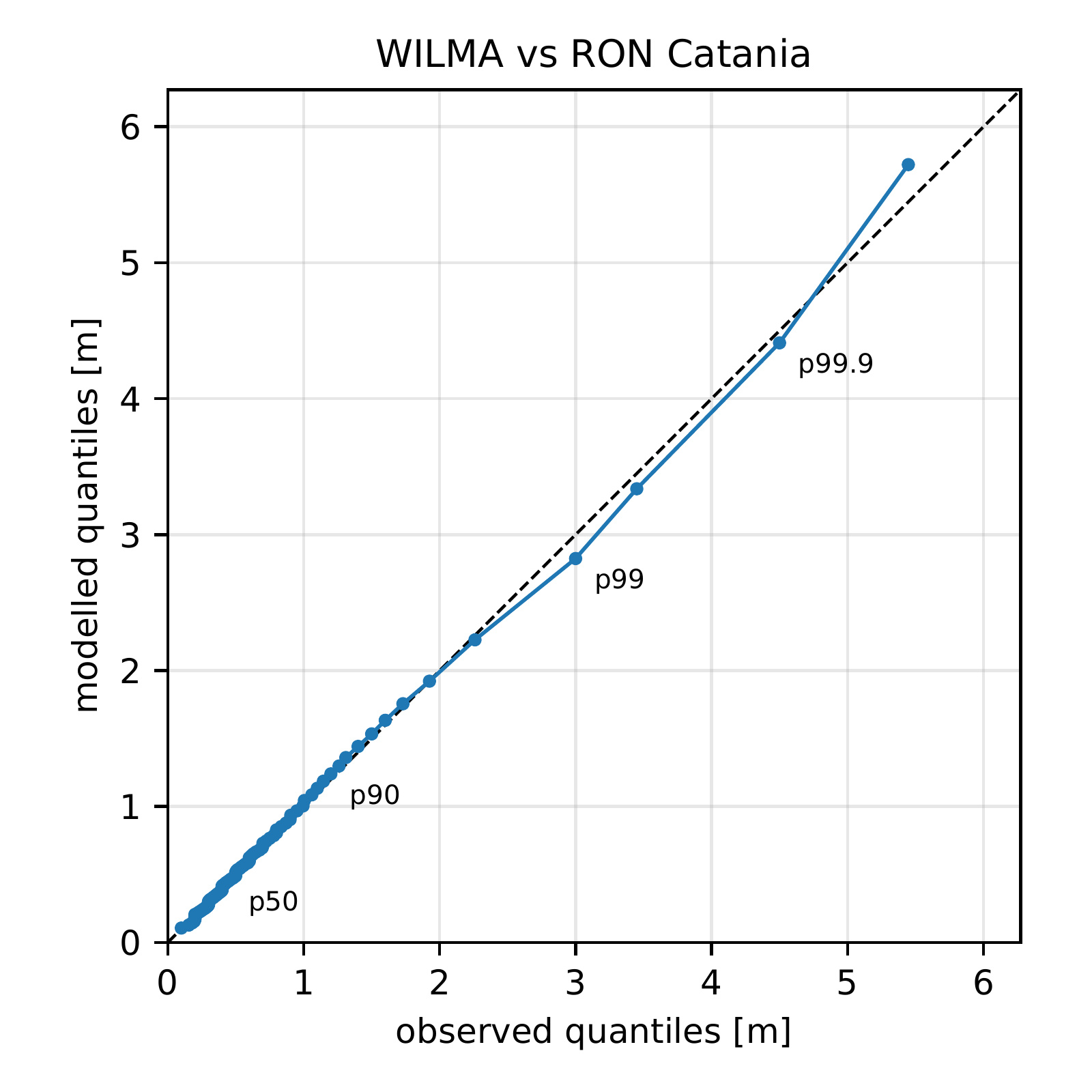}\\[-1mm]
{\small\textbf{(B)} \wavds}
\end{minipage}
\caption{RON buoy of Catania (Ionian Sea), 1989--2014: density scatter plot (left; colors give the number of hourly pairs per hexagonal bin on a log scale, dashed line 1:1, red line best fit through the origin) and quantile--quantile plot (right; 1st to 99.99th percentiles, selected percentiles labelled) of hourly $H_s$ against the buoy for \textbf{(A)} CMEMS-WAV and \textbf{(B)} \wavds.}\label{fig:catania}
\end{figure}

\begin{figure}[h!]
\centering
\begin{minipage}{\textwidth}\centering
\includegraphics[width=0.44\textwidth]{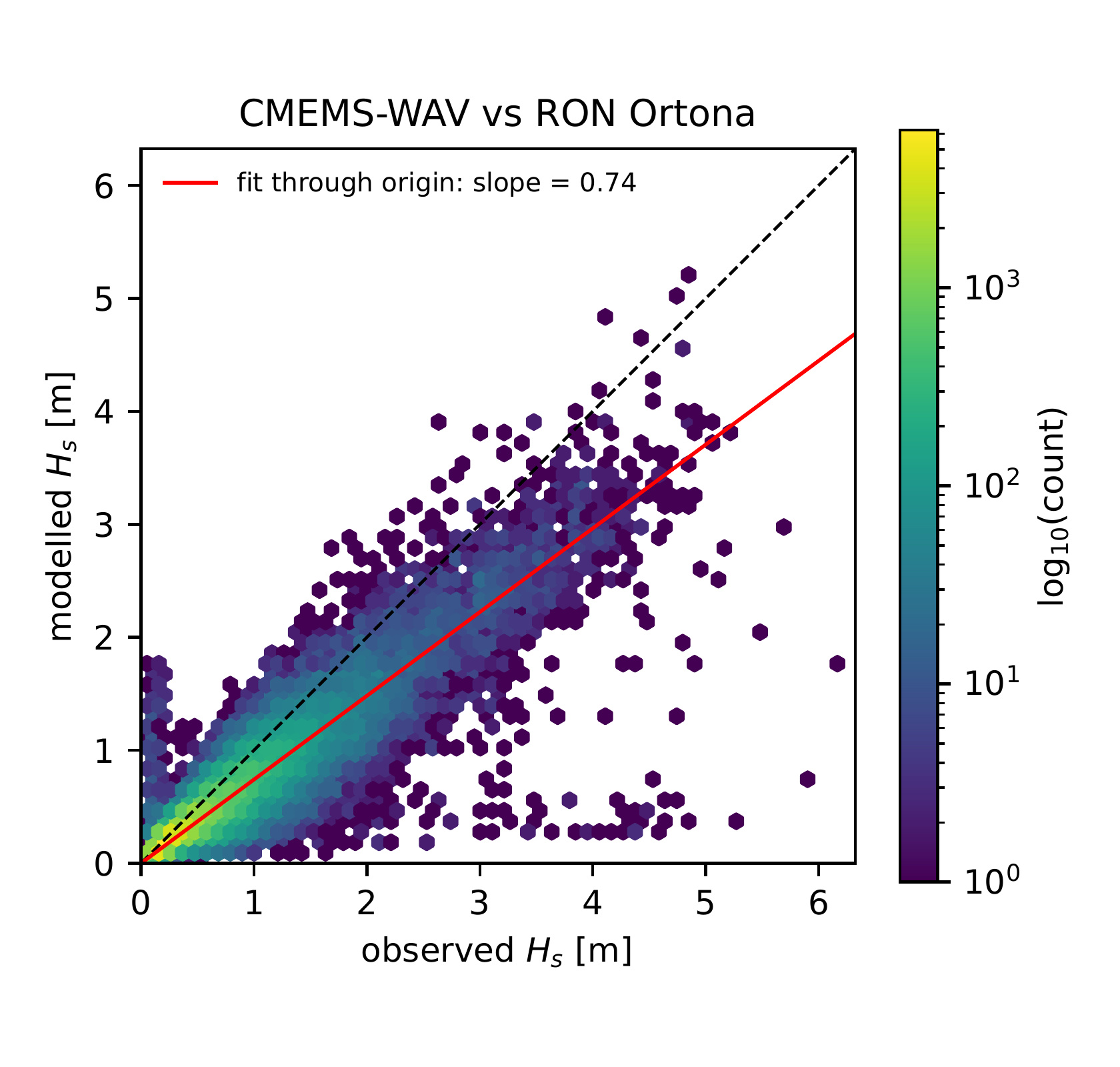}\hspace{0.03\textwidth}%
\includegraphics[width=0.44\textwidth]{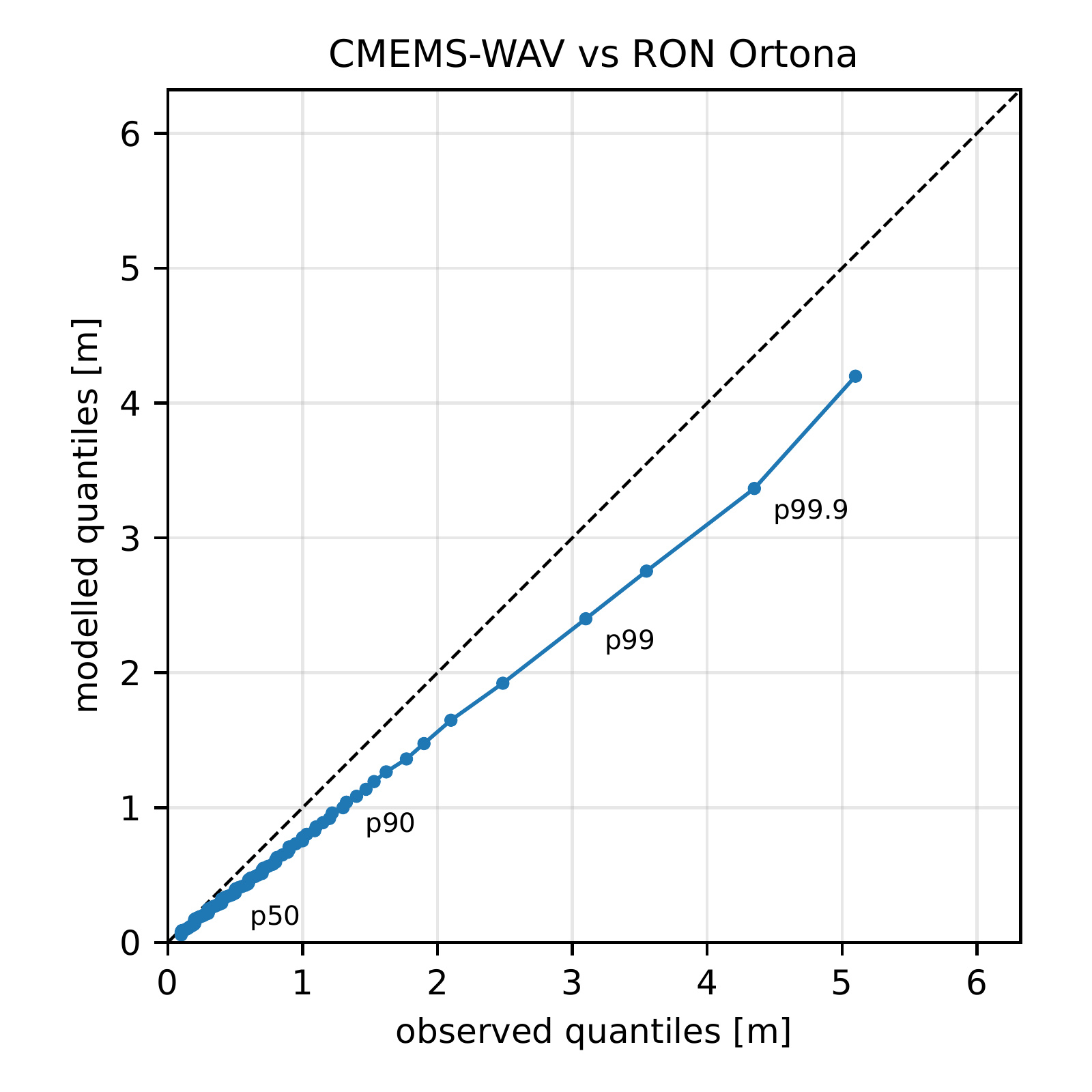}\\[-1mm]
{\small\textbf{(A)} CMEMS-WAV}
\end{minipage}\\[3mm]
\begin{minipage}{\textwidth}\centering
\includegraphics[width=0.44\textwidth]{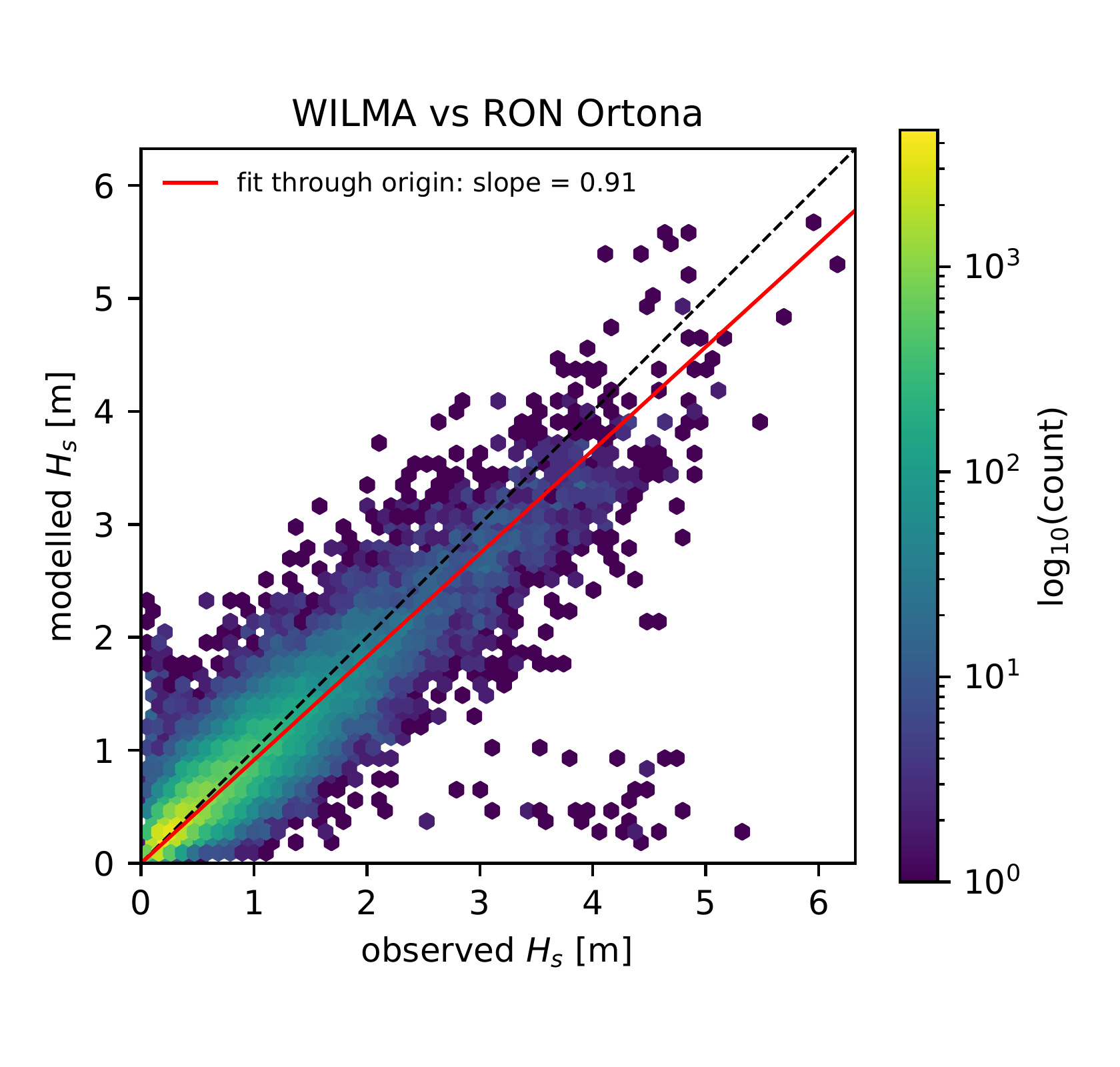}\hspace{0.03\textwidth}%
\includegraphics[width=0.44\textwidth]{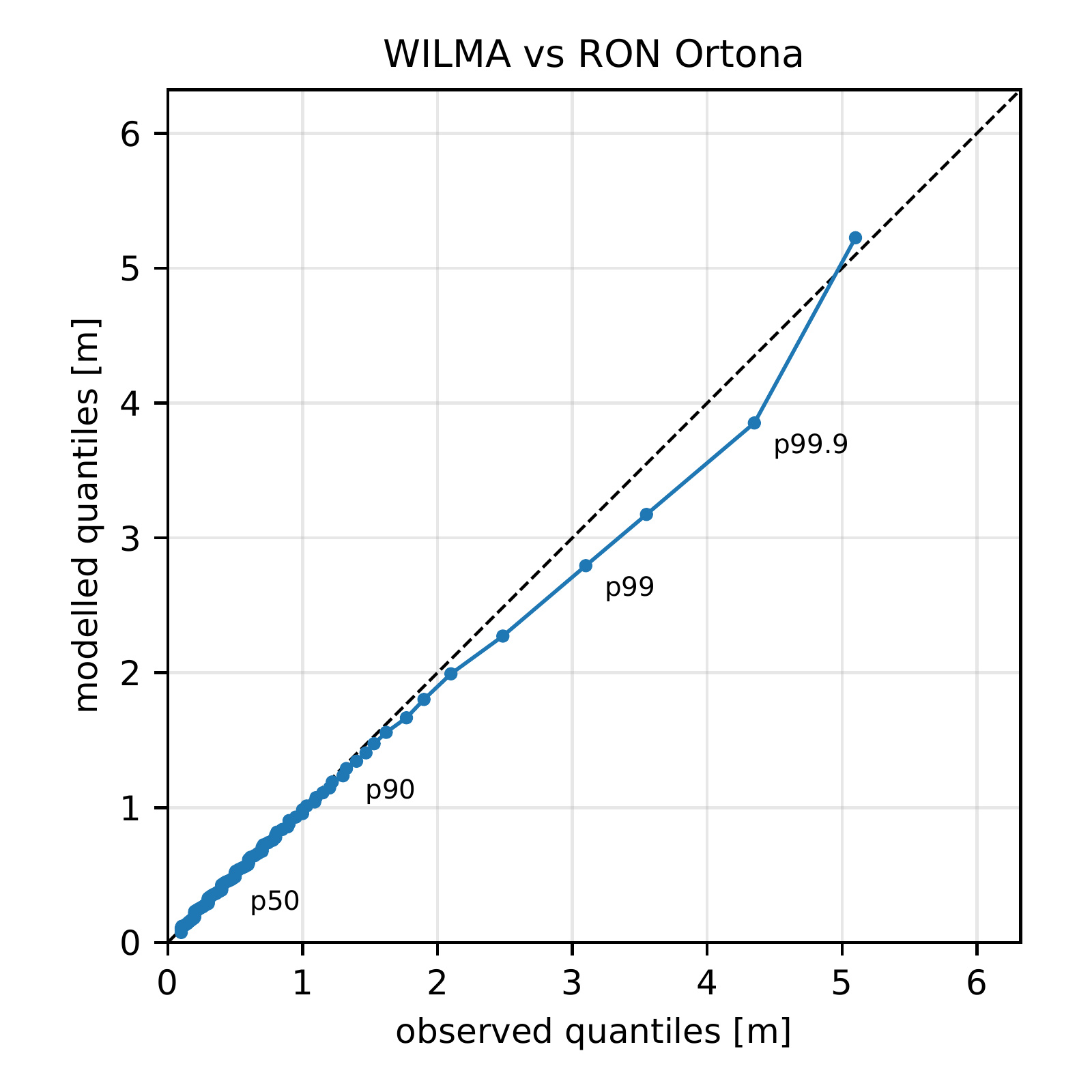}\\[-1mm]
{\small\textbf{(B)} \wavds}
\end{minipage}
\caption{RON buoy of Ortona (central Adriatic Sea), 1989--2011: density scatter plot (left; colors give the number of hourly pairs per hexagonal bin on a log scale, dashed line 1:1, red line best fit through the origin) and quantile--quantile plot (right; 1st to 99.99th percentiles, selected percentiles labelled) of hourly $H_s$ against the buoy for \textbf{(A)} CMEMS-WAV and \textbf{(B)} \wavds.}\label{fig:ortona}
\end{figure}

Figure~\ref{fig:map} shows the locations of the fifteen RON stations and Supplementary material (not available here) lists their positions and the periods over which buoy, CMEMS-WAV and \wavds\ data overlap: six stations (Alghero, Crotone, La Spezia, Mazara del Vallo, Monopoli, Ponza) cover the whole 1989--2023 period, the others between 8 and 24 years, for a total of 1.34 million hourly pairs.
For each station the half-hourly significant wave height of the buoy was averaged to hourly values and paired with the hourly $H_s$ of CMEMS-WAV at the nearest sea cell and of \wavds\ at the nearest node (see Section \ref{subsec:obs}). The metrics of Section \ref{subs:val} were then computed over all pairs of the common period (Table~\ref{tab:skill}) and the matched series were used for the density scatter plots and the quantile--quantile plots, Figures~\ref{fig:laspezia}--\ref{fig:ortona} for one buoy per sub-basin: La Spezia for the Ligurian Sea, Civitavecchia for the Tyrrhenian Sea, Catania for the Ionian Sea and Ortona for the Adriatic Sea (Supplementary materials, not available here, for the other eleven buoys).

Both datasets reproduce the hourly variability of the buoys well, with correlations between 0.90 and 0.98 and scatter indices between 0.20 and 0.46, the lowest values at the exposed open-sea stations (Mazara del Vallo, Alghero, Ponza, Palermo) and the highest in the northern Adriatic (Venezia, Ortona), where the sea state is controlled by the fetch-limited, orographically channelled bora, and at Catania for CMEMS-WAV. We claim that the high scatter index of Catania has a different origin: the buoy is sheltered by Sicily and Mount Etna from all westerly winds and its mean $H_s$ (0.62~m) is the second lowest of the network and its storms arrive from the east and south-east (levante and sirocco, 96\% of the hours with $H_s \ge 2$~m) after a fetch of several hundred kilometers across the Ionian Sea; accordingly, the scatter index of Catania drops from 0.42 to 0.32 once the systematic underestimation of the benchmark is removed by \wavds, whereas at Venezia and Ortona it stays in the range 0.37--0.46 with both datasets. CMEMS-WAV underestimates $H_s$ at 13 of the 15 stations: the slope of the best-fit line through the origin is 0.73--0.82 at Venezia, Ortona, Catania, Monopoli and Ancona, 0.86--0.89 at Alghero, La Spezia, Cetraro, Civitavecchia and Siniscola, and close to one only at Mazara del Vallo, Cagliari and Crotone. The 99th percentile is underestimated by 9--23\% in the Adriatic and Ionian seas, and the underestimation is largest in winter, i.e. suggesting that during the bora and mistral episodes the intensity is likely to be smoothed by the 0.25$^\circ$ ERA5 winds. \wavds\ removes most of this systematic error: the slope lies between 0.89 and 1.04 at 13 stations and the bias within $\pm0.07$~m, the ratio of the 99th percentiles is 0.90--1.05 in the Adriatic and Ionian seas. The exceptions are the exposed western stations of Alghero and La Spezia, where both datasets underestimate by about 14\%, with a 15\% underestimation of the 99th percentile that is common to \wavds\ and CMEMS-WAV and therefore points to the common ERA5 large-scale forcing, or to the buoy exposure, rather than to the downscaling. The random component of the error is not reduced by the downscaling: the average scatter index is 0.32 for \wavds\ against 0.31 for CMEMS-WAV and the correlation 0.93 against 0.94, a small difference that is consistent with the assimilation of altimeter $H_s$ in the benchmark, which constrains the timing and amplitude of individual events, and with the larger spatial variability of a 2.5-km wind field.
Finally, the skill of both datasets is stable over the 1989-2023 validation period (Supplementary materials not available here): for \wavds\ the weighted slope is 0.93--0.94 and the scatter index 0.30--0.33 in each of the sub-periods 1989--1999, 2000--2009 and 2010--2023. No
performance drift is detectable over the period covered by the RON network. This result supports temporal consistency over the observed decades, but does not directly validate the pre-1989 part of the hindcast.

The density scatter plots and the quantile--quantile plots of Figures~\ref{fig:laspezia}--\ref{fig:ortona} show where in the distribution the two datasets differ. At La Spezia (Figure~\ref{fig:laspezia}) the two quantile curves are nearly superposed: both datasets follow the diagonal up to the 90th percentile and fall below it in the upper tail, with the 99.9th percentile at 5.2--5.5~m against 6~m observed, i.e. the common 15\% underestimation of the long-fetch storms. At Civitavecchia (Figure~\ref{fig:civitavecchia}) \wavds\ stays on the diagonal up to the highest quantiles (4~m), whereas CMEMS-WAV departs from it above the 90th percentile and reaches 3.5~m at the 99.9th. The contrast is strongest in the Ionian and Adriatic seas: at Catania (Figure~\ref{fig:catania}) the CMEMS-WAV quantiles lie below the diagonal from the median upward (slope 0.79, 99th-percentile ratio 0.85) and the scatter cloud is tilted below the one-to-one line, while \wavds\ (slope 0.97) is centred on the diagonal with a symmetric scatter; at Ortona (Figure~\ref{fig:ortona}) CMEMS-WAV underestimates every quantile above 1~m (slope 0.74, 99.9th percentile 4.2~m against 5.1~m) and \wavds\ (slope 0.91) follows the diagonal up to the 90th percentile and loses about 10\% between the 90th and the 99.9th. In all four cases the scatter of \wavds\ is not narrower than that of the benchmark, consistent with the scatter indices of Table~\ref{tab:skill}.

\begin{table}[h!]
\caption{Skill of CMEMS-WAV and \wavds\ against the hourly RON buoys $H_s$ over the common periods: bias and RMSE (m), scatter index SI, correlation $r$, $\beta$ slope of the best-fit line through the origin and $\rho_{99}$ ratio of the modelled to the observed 99th percentile. The last row is the average over the 15 stations; bold numbers indicate the best score.}
\label{tab:skill}
\begin{center}
\footnotesize
\begin{tabular}{l|rrrrrr|rrrrrr}
\hline
 & \multicolumn{6}{c|}{CMEMS-WAV} & \multicolumn{6}{c}{\wavds} \\
Station & bias & RMSE & SI & $r$ & $\beta$ & $\rho_{99}$ & bias & RMSE & SI & $r$ & $\beta$ & $\rho_{99}$ \\
\hline
Alghero & -0.13 & 0.29 & 0.24 & 0.98 & 0.88 & 0.89 & -0.11 & 0.36 & 0.30 & 0.96 & 0.86 & 0.85 \\
Ancona & -0.13 & 0.26 & 0.35 & 0.92 & 0.82 & 0.86 & -0.04 & 0.25 & 0.33 & 0.91 & 0.93 & 0.97 \\
Cagliari & +0.01 & 0.19 & 0.28 & 0.92 & 1.02 & 1.11 & -0.02 & 0.18 & 0.27 & 0.92 & 0.98 & 1.05 \\
Catania & -0.15 & 0.26 & 0.42 & 0.91 & 0.79 & 0.85 & +0.00 & 0.20 & 0.32 & 0.93 & 0.97 & 0.94 \\
Cetraro & -0.08 & 0.22 & 0.30 & 0.96 & 0.88 & 0.91 & -0.04 & 0.23 & 0.32 & 0.94 & 0.89 & 0.86 \\
Civitavecchia & -0.07 & 0.21 & 0.29 & 0.93 & 0.89 & 0.90 & -0.04 & 0.23 & 0.33 & 0.91 & 0.92 & 0.95 \\
Crotone & -0.04 & 0.22 & 0.29 & 0.95 & 0.94 & 1.00 & +0.07 & 0.25 & 0.34 & 0.93 & 1.04 & 1.02 \\
La Spezia & -0.11 & 0.24 & 0.30 & 0.95 & 0.86 & 0.86 & -0.10 & 0.28 & 0.35 & 0.92 & 0.85 & 0.86 \\
Mazara del Vallo & -0.01 & 0.20 & 0.20 & 0.96 & 0.98 & 1.02 & -0.01 & 0.26 & 0.26 & 0.94 & 0.97 & 0.99 \\
Monopoli & -0.13 & 0.25 & 0.37 & 0.91 & 0.81 & 0.86 & -0.02 & 0.23 & 0.33 & 0.91 & 0.96 & 1.00 \\
Ortona & -0.15 & 0.29 & 0.45 & 0.91 & 0.74 & 0.77 & -0.01 & 0.24 & 0.37 & 0.91 & 0.91 & 0.90 \\
Palermo & -0.05 & 0.21 & 0.26 & 0.96 & 0.92 & 0.95 & -0.04 & 0.24 & 0.29 & 0.94 & 0.93 & 0.94 \\
Ponza & -0.06 & 0.22 & 0.25 & 0.95 & 0.93 & 0.99 & -0.04 & 0.25 & 0.28 & 0.94 & 0.94 & 0.96 \\
Siniscola & -0.09 & 0.20 & 0.27 & 0.95 & 0.88 & 0.91 & +0.00 & 0.21 & 0.29 & 0.93 & 1.00 & 0.99 \\
Venezia & -0.14 & 0.25 & 0.46 & 0.92 & 0.73 & 0.80 & -0.04 & 0.22 & 0.40 & 0.90 & 0.89 & 0.92 \\
\hline
All & -0.09 & \textbf{0.24} & \textbf{0.31} & \textbf{0.94} & 0.87 & 0.91 & \textbf{-0.03} & 0.25 & 0.32 & 0.93 & \textbf{0.94} & \textbf{0.94} \\
\hline
\end{tabular}
\end{center}
\end{table}
 
In summary, the added value of the WILMA modelling chain at the buoy sites is a reduction of the systematic underestimation of wave height in coastal and semi-enclosed basins, where it matters most for operational thresholds, without a corresponding improvement in hour-by-hour scatter. Two cautions apply to points not covered by the validation. The buoys are moored in 50--100~m of water within a few kilometers of the Italian coast, where the \wavds\ mesh is 1--3~km and the winds come from the 2.5-km MOLOCH grid. The skill of Table~\ref{tab:skill} can be taken as representative of other coastal points of the same basins, and in the open sea the two datasets converge (Mazara del Vallo, Ponza), so that the altimeter-based validation of CMEMS-WAV also bounds the error of \wavds\ offshore. Along the non-Italian coasts (Gulf of Lion, Spain, the Balkans, Greece, North Africa), however, \wavds\ is forced by the 7-km BOLAM winds and the mesh is coarser (about 6~km): the added value shown here cannot be assumed there and the skill is expected to be closer to that of CMEMS-WAV; this is the purpose of the basin-scale comparison with altimetry of Section \ref{subsec:val_alt}.

\subsection{Basin-scale validation against altimetry}\label{subsec:val_alt}
\begin{figure}[h!]
\begin{center}
\includegraphics[width=\textwidth]{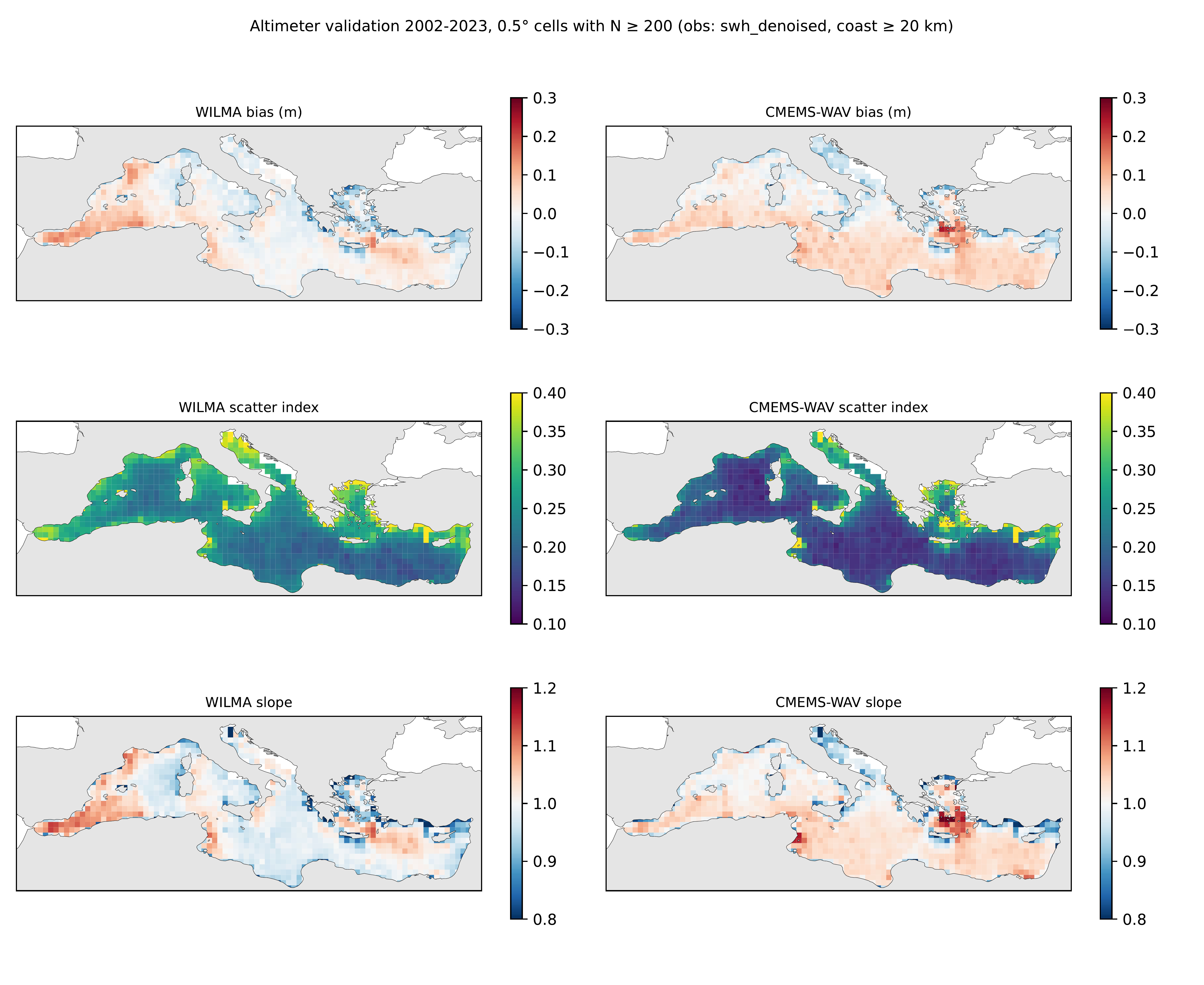}
\end{center}
\caption{Validation against the along-track altimeter $H_s$ over 2002--2023 on 0.5$^\circ$ cells: bias (top), scatter index (middle) and slope of the best-fit line through the origin (bottom) for \wavds\ (left) and CMEMS-WAV (right). Samples closer than 20~km to the coast are excluded.}\label{fig:altmaps}
\end{figure}

Over 2002--2023 the altimeter record provides 7.3 million samples in the Mediterranean farther than 20~km from the coast and from the missions listed in Section \ref{subsec:obs}, which reduce to 1.15 million pairs after the averaging on 0.5$^\circ$ cells within the eight sub-regions (data belonging to the Atlantic Ocean portion west of the Strait of Gibraltar, inside the WW3 mesh but outside the sub-regions, are excluded: there \wavds\ strongly underestimates $H_s$ because no wave spectrum enters the domain through its open boundary, a known limitation of the configuration). Table~\ref{tab:alt} gives the skill by sub-region and Figure~\ref{fig:altmaps} the maps of bias, scatter index and slope on the cells with at least 200 pairs.

\begin{table}[h!]
\caption{Skill of CMEMS-WAV and \wavds\ against the along-track altimeter $H_s$ over the 2002--2023 period and by sub-regions (Figure~\ref{fig:map}): bias and RMSE (m), scatter index SI, correlation $r$, $\beta$ slope through the origin and $\rho_{99}$ ratio of the 99th percentiles. The last row is computed over the union of the eight sub-regions; bold numbers indicate the best score.}
\label{tab:alt}
\begin{center}
\footnotesize
  \begin{tabular}{l|rrrrrr|rrrrrr}
  \hline
   & \multicolumn{6}{c|}{CMEMS-WAV} & \multicolumn{6}{c}{\wavds} \\
  Region & bias & RMSE & SI & $r$ & $\beta$ & $\rho_{99}$ & bias & RMSE & SI & $r$ & $\beta$ & $\rho_{99}$ \\
  \hline
  Alboran & +0.02 & 0.22 & 0.22 & 0.95 & 1.01 & 1.02 & +0.06 & 0.31 & 0.31 & 0.92 & 1.06 & 1.11 \\
  South-West & +0.04 & 0.20 & 0.17 & 0.97 & 1.02 & 1.03 & +0.05 & 0.29 & 0.25 & 0.95 & 1.01 & 1.00 \\
  North-West & 0.00 & 0.22 & 0.18 & 0.98 & 1.00 & 1.02 & +0.01 & 0.32 & 0.25 & 0.95 & 0.99 & 0.97 \\
  Tyrrhenian & -0.01 & 0.21 & 0.22 & 0.96 & 1.00 & 1.03 & -0.03 & 0.27 & 0.28 & 0.93 & 0.98 & 0.99 \\
  Adriatic & -0.07 & 0.24 & 0.29 & 0.92 & 0.94 & 1.00 & -0.03 & 0.28 & 0.34 & 0.89 & 0.98 & 1.04 \\
  Ionian & +0.04 & 0.19 & 0.17 & 0.97 & 1.02 & 1.03 & -0.01 & 0.25 & 0.23 & 0.95 & 0.98 & 0.98 \\
  Aegean & +0.03 & 0.26 & 0.27 & 0.93 & 1.03 & 1.04 & -0.04 & 0.28 & 0.30 & 0.91 & 0.97 & 1.01 \\
  Levantine & +0.03 & 0.20 & 0.19 & 0.96 & 1.01 & 1.03 & 0.00 & 0.24 & 0.23 & 0.94 & 0.99 & 0.99 \\
  \hline
  All & +0.02 & \textbf{0.21} & \textbf{0.19} & \textbf{0.97} & 1.01 & 1.02 & \textbf{0.00} & 0.27 & 0.25 & 0.94 & 0.99 & \textbf{0.99} \\
  \hline
  \end{tabular}
\end{center}
\end{table}

At the basin scale \wavds\ is unbiased: the slope of the best-fit line through the origin is 0.99 over the eight sub-regions, the ratio of the 99th percentiles 0.99, and the sub-regional slopes lie between 0.97 and 1.01 everywhere except in the Alboran Sea, where \wavds\ overestimates by 6~cm (slope 1.06, 99th-percentile ratio 1.11). This holds also outside the MOLOCH domain, where the forcing is the 7-km BOLAM wind: the Ionian, Levantine and Aegean seas and the North-Western Mediterranean have slopes of 0.97--0.99 and 99th-percentile ratios of 0.97--1.01, so that the absence of a systematic error, demonstrated at the Italian buoys in Section \ref{subsec:val_ron}, extends to the whole basin. The scatter index of \wavds\ ranges from 0.23 in the open Ionian and Levantine seas to 0.34 in the Adriatic, with the familiar pattern of larger relative errors in the semi-enclosed, fetch-limited basins (Adriatic, Aegean, Alboran) that all Mediterranean wave models share \citep{ravdas2018implementation,barbariol2021wind}. CMEMS-WAV has a lower scatter index in every sub-region (0.17--0.29) and a higher correlation (0.92--0.98 against 0.89--0.95), as expected from a reanalysis that assimilates these very observations and whose hour-by-hour evolution is therefore constrained toward them.

Its systematic error, however, is not uniformly smaller: in the Adriatic Sea CMEMS-WAV underestimates also in the open sea (bias $-0.07$~m, slope 0.94, dropping to 0.8--0.9 in the cells closest to the Italian and Croatian coasts), while \wavds\ has a slope of 0.98, and in the Ionian, Levantine and Aegean seas it overestimates (slope 1.02--1.03). The altimeter thus confirms, independently of the buoys, that the \wavds\ modelling chain reduces the systematic underestimation found for CMEMS-WAV in the semi-enclosed basins (such as the Adriatic Sea), whereas the random component of the error is lower in the assimilating benchmark.

The maps of Figure~\ref{fig:altmaps} locate the sub-regional values of Table~\ref{tab:alt}. The bias of \wavds\ is within $\pm 0.05$~m over most of the basin, positive (0.1--0.2~m, slope 1.1) in the Alboran Sea and along the Algerian coast and in the Gulf of Lion, and negative ($-0.1$~m, slope 0.9) in the Aegean Sea, in the northern Adriatic and in the coastal cells of the eastern basin. CMEMS-WAV has a uniform slight positive bias (about $+0.05$~m) in the open sea, a positive bias of up to 0.3~m (slope 1.2) in the Cretan Sea and a negative bias in the northern Adriatic and northern Aegean, where the slopes fall to 0.85--0.9 for both datasets. The scatter index of \wavds\ is 0.20--0.25 in the open sea against 0.15 for the benchmark, which assimilates these observations, and both rise to 0.30--0.40 in the Adriatic, in the Aegean, in the Alboran Sea and in the cells adjacent to the 20-km coastal mask, where the fetch-limited sea states have the lowest mean $H_s$.

\subsection{Validation of the operational products against the buoys}\label{subsec:val_ope_pro}
The monthly tables of Equations~\ref{eq:nac}--\ref{eq:exceed} were computed, from the buoy, \wavds\ and CMEMS-WAV series at the fifteen RON sites, for an operation of $D = 24$~h and for the two thresholds equal to $1.5$~m and $2.5$~m. The results are presented for the four buoys of Figures~\ref{fig:laspezia}--\ref{fig:ortona}, chosen as representative of the Ligurian (La Spezia), Tyrrhenian (Civitavecchia), Ionian (Catania) and Adriatic (Ortona) seas. Tables~\ref{tab:windows15} and \ref{tab:windows25} give the relative error of the annual mean of each product, for \wavds\ and for the benchmark, with respect to the same product computed from the buoy. The three pairs of columns refer, from left to right, to the number of accessible windows $N_{ac}$, to the waiting time $N_{wa}$ and to the exceedance hours $E_M$. The other eleven buoys are available  in Supplementary materials not available here.

\begin{table}[h!]
\caption{Relative error (\%) of the annual mean of the monthly weather-window products for an operation of $D = 24$~h under $H_s < 1.5$~m, computed from \wavds\ (WILMA) and from the benchmark (CMEMS-WAV) with respect to the same products computed from the RON buoy series over the common period, at the four buoys of Figures~\ref{fig:laspezia}--\ref{fig:ortona}: number of accessible windows $N_{ac}$ (Equation~\ref{eq:nac}), waiting time $N_{wa}$ (Equation~\ref{eq:nwa}) and exceedance hours $E_M$ (Equation~\ref{eq:exceed}) for $H_e = H_c$. Negative values: the model gives fewer
    windows, shorter waits or fewer hours above the threshold than the buoy. The other eleven buoys are in available in Supplementary materials not available here.}
\label{tab:windows15}
\begin{center}
\begin{tabular}{l|cc|cc|cc}
\hline
 & \multicolumn{2}{c|}{Accessible windows $N_{ac}$} & \multicolumn{2}{c|}{Waiting time $N_{wa}$} & \multicolumn{2}{c}{Exceedance hours $E_M$} \\
Station & WILMA & CMEMS-WAV & WILMA & CMEMS-WAV & WILMA & CMEMS-WAV \\
\hline
La Spezia     & -6 & -9  & -11 & -15 & -19 & -23 \\
Civitavecchia & -6 & -14 & -12 & -16 & -9  & -23 \\
Catania       & 0  & -10 & -2  & -18 & +3  & -36 \\
Ortona        & -5 & -14 & -4  & -32 & -13 & -53 \\
\hline
\end{tabular}
\end{center}
\end{table}

\begin{table}[h!]
\caption{As in Table \ref{tab:windows15} but for $H_s$ threshold equal to 2.5 m. The other eleven buoys are available in Supplementary materials not available here.}
\label{tab:windows25}
\begin{center}
\begin{tabular}{l|cc|cc|cc}
\hline
 & \multicolumn{2}{c|}{Accessible windows $N_{ac}$} & \multicolumn{2}{c|}{Waiting time $N_{wa}$} & \multicolumn{2}{c}{Exceedance hours $E_M$} \\
Station & WILMA & CMEMS-WAV & WILMA & CMEMS-WAV & WILMA & CMEMS-WAV \\
\hline
  La Spezia     & -9 &  -8 & -25 & -24 & -38 & -36\\
  Civitavecchia & -8 & -12 & -12 & -24 & -20 & -40\\
  Catania       & -2 &  -5 &  -4 & -10 & -11 & -38\\
  Ortona        & -2 &  -6 &  -8 & -18 & -23 & -65\\
\hline
\end{tabular}
\end{center}
\end{table}

\begin{figure}[h!]
\begin{center}
\includegraphics[width=\textwidth]{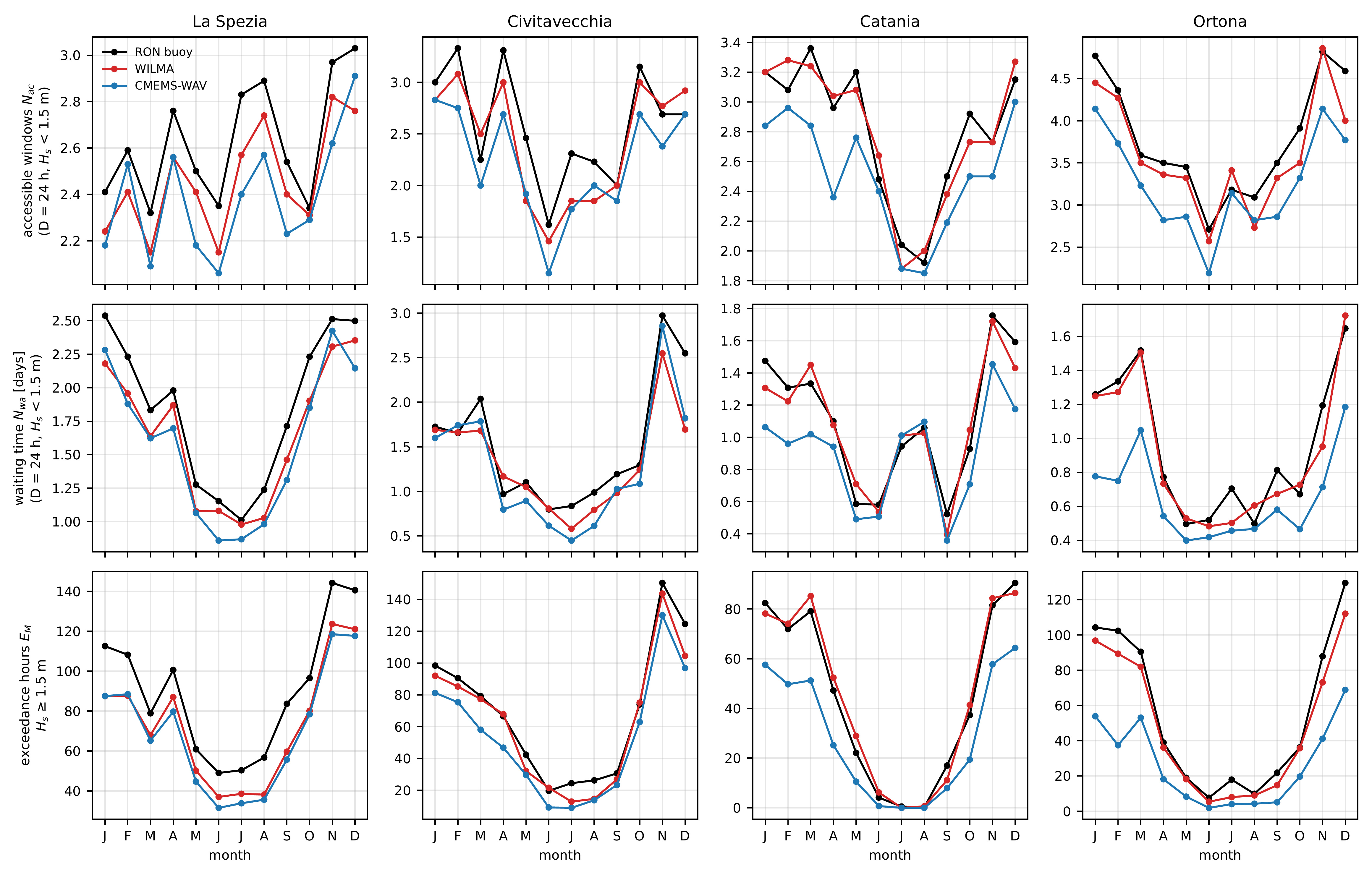}
\end{center}
\caption{Validation of the operational products at the four buoys of Figures~\ref{fig:laspezia}--\ref{fig:ortona}. Top: monthly number of accessible windows $N_{ac}$ (Equation~\ref{eq:nac}) for an operation of $D = 24$~h under $H_s < 1.5$~m. Middle: monthly waiting time $N_{wa}$ (Equation~\ref{eq:nwa}). Bottom: monthly hours with $H_s \ge 1.5$~m (Equation~\ref{eq:exceed}). Data are computed over the common period from the RON buoy (black), \wavds\ (red) and CMEMS-WAV (blue) hourly series. The remeaning eleven buoys are in Supplementary materials (not available here).}\label{fig:products}
\end{figure}

\begin{figure}[h!]
  \begin{center}
  \includegraphics[width=\textwidth]{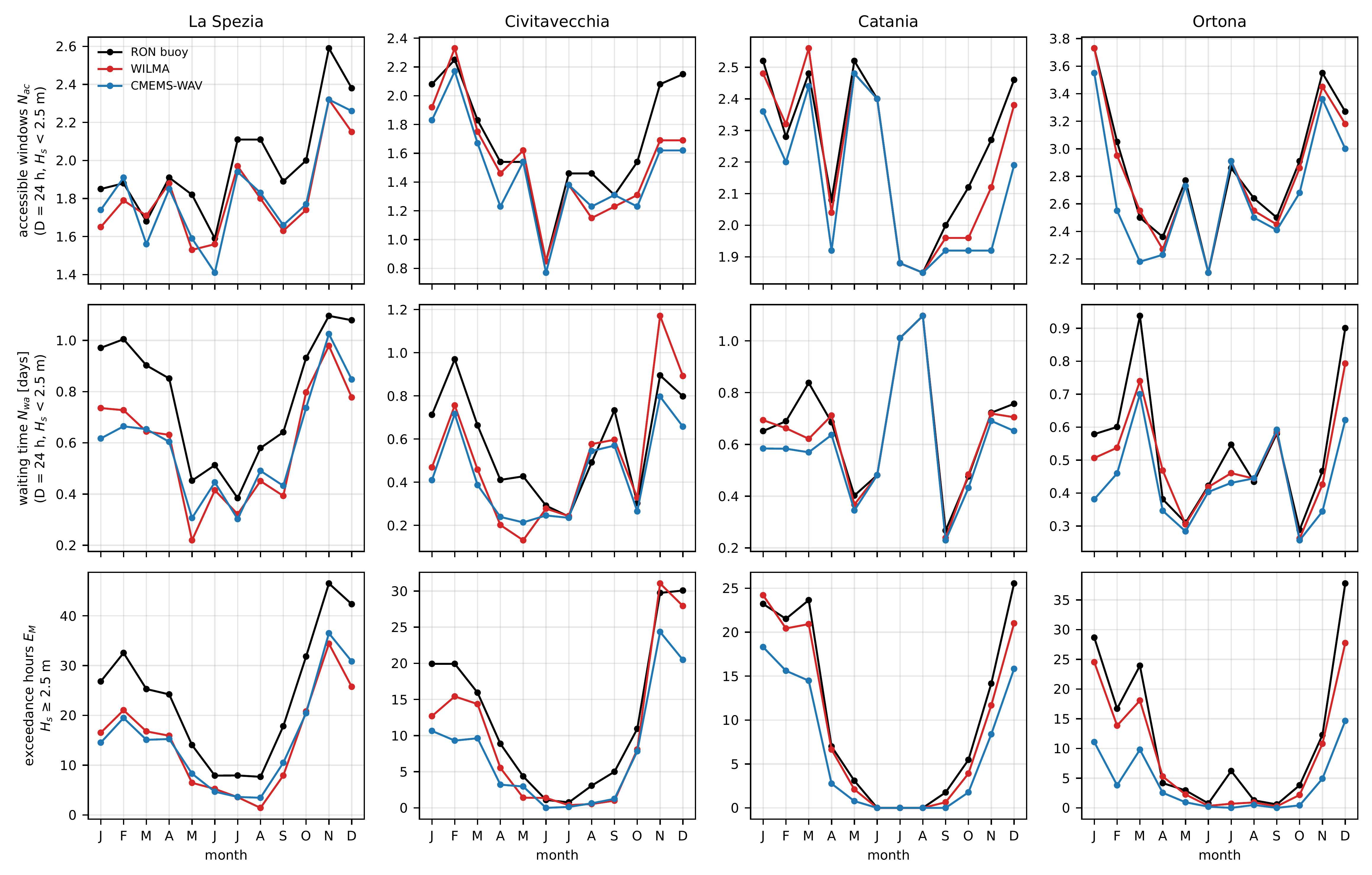}
  \end{center}
  \caption{As in Figure~\ref{fig:products} but for a threshold equal to 2.5~m. The other eleven buoys are in Supplementary materials (not available here).}\label{fig:products25}
  \end{figure}

The relative errors of the annual means separate the four buoys into two groups. In the Ligurian and   Tyrrhenian seas the error of \wavds\ is smaller than that of the benchmark, but the difference is limited. At La Spezia, at 1.5~m, the error of CMEMS-WAV is 1.2--1.5 times that of   \wavds\ on the three products, and both datasets underestimate the number of windows, the waiting time and the exceedance hours. At Civitavecchia the ratio is 1.3 on the waiting time and 2.3--2.6 on the number of windows and on the exceedance hours. At 2.5~m the ratio is 1.5--2.0 at Civitavecchia and 0.9--1.0 at La Spezia, where both datasets underestimate the  waiting time by approximately 25\% and the exceedance hours by 36--38\%. Other buoys exposed to the same fetches (Alghero, Ponza, Palermo, Cetraro) give ratios of  1.2--1.9 on the exceedance hours at 1.5~m and of 0.7--1.0 at 2.5~m (Supplementary materials, not available here). In the Adriatic and at the Ionian coast of Sicily the difference between the two  datasets is larger. At Catania, at 1.5~m, the errors of \wavds\ are within 3\% on the three products, those of CMEMS-WAV are $-10$, $-18$ and $-36\%$; at Ortona the error of  CMEMS-WAV is 3, 8 and 4 times that of \wavds\ on the number of windows, the waiting time and the exceedance hours respectively ($-14$, $-32$ and $-53\%$ against $-5$, $-4$ and  $-13\%$). At 2.5~m the ratio is 2.5--3.5 at both stations; the error of CMEMS-WAV on the exceedance hours is $-38\%$ at Catania and $-65\%$ at Ortona, that of \wavds\ $-11$ and  $-23\%$. At the buoys shown in Supplementary materials (not available here) and belonging to the Adriatic Sea (Monopoli, Ancona and Venezia) the ratios of errors on waiting time and exceedance hours are 3--10 at 1.5~m. At the four buoys the errors on the exceedance hours of both datasets increase from 1.5 to  2.5~m, consistently with the position of the threshold in the upper tail of the $H_s$ distribution (Section \ref{subsec:val_ron}).
Figures~\ref{fig:products} and \ref{fig:products25} show the annual cycle of the same three quantities, in the same order from top to bottom, for the buoy (black), \wavds\ (red) and CMEMS-WAV (blue).

At the four buoys the three products have a common seasonal cycle, with maxima of the number of windows, of the   waiting time and of the exceedance hours between October and April and minima between June and August, and the differences between the datasets are concentrated in the months of  maximum. At La Spezia the \wavds\ and CMEMS-WAV curves are superposed in the three panels and lie below the buoy from October to April: between November and February the buoy records 108--144~h per month above 1.5~m, the two datasets 87--124~h; from May to September the three curves are within 10~h. At Civitavecchia \wavds\ is within 7~h of the buoy on the   exceedance hours from October to April and CMEMS-WAV is 15--25~h lower; from June to August both datasets give 13--15~h against 20--26~h observed. A summer underestimation of   comparable size is found at Ponza and Cetraro (Supplementary materials, not available here). At Catania the \wavds\ curve follows the buoy within 6~h in every month of the exceedance hours and within 0.1~days on the waiting time, while CMEMS-WAV gives 58--64~h per month above 1.5~m from November to January against 82--90~h observed, a waiting time of 1.0--1.1~days in  January--March against 1.3--1.5~days and 0.3--0.6 windows per month fewer from October to May. At Ortona the differences are the largest of the four buoys: in December the exceedance  hours are 130~h for the buoy, 112~h for \wavds\ and 69~h for CMEMS-WAV; from January to March the waiting time is 1.3--1.5~days for the buoy and for \wavds\ and 0.75--1.05~days for CMEMS-WAV, and the number of windows of CMEMS-WAV is 0.4--0.7 per month below the buoy, that of \wavds\ within 0.3. The same seasonal pattern, with CMEMS-WAV at about half of the observed exceedance hours from November to March, is found at Monopoli, Ancona and Venezia (Supplementary materials, not available here).

Figure \ref{fig:products25} shows that at 2.5~m the exceedance hours are an order of magnitude smaller than at 1.5~m and, at the four buoys, exceed 10~h per month only from October to April and the differences between the datasets are confined to these months. At La Spezia the two datasets give 15--21~h per month above 2.5~m from January to April against 24--33~h observed, and a waiting time of 0.6--0.75~days in January--February against 1.0~day. At Civitavecchia \wavds\ is within 2~h of the buoy in November--December and 5--7~h lower in January--February, where CMEMS-WAV is 9--11~h lower. At Catania, from November to March, \wavds\ is within 5~h of the observed exceedance hours and CMEMS-WAV at 60--80\% of them. At Ortona the observed exceedance hours of January, March and December (29, 24 and 38~h) are 24, 18 and 28~h in \wavds\ and 11, 10 and 15~h in CMEMS-WAV, and the waiting time of March (0.94~days) is 0.74 and 0.70~days respectively. The number of windows of both datasets is within 0.3 per month of the buoy at the four sites, except CMEMS-WAV at Ortona in February--March and at Catania in October--December (0.2--0.4 fewer). In July and August the Catania panels of Figure~\ref{fig:products25} show a minimum of the number of windows and a maximum of the waiting time (about one day, the highest value of   the year at this buoy), identical in the three series. This is not a feature of the sea state. In 26 years the Catania buoy has never recorded $H_s$ above 1.7~m in July or August,  and the two models never exceed 2.5~m in these months either: the threshold is never reached, each month is a single accessible window and the waiting time on weather is zero. The  waiting time of Equation~\ref{eq:nwa}, however, is the ratio between the non-accessible hours of the month and the number of windows. In a month without exceedances the only non-accessible hours are those masked for the gaps of the buoy record, about 6\% of the month at Catania in July and August, and the number of windows is at its minimum of about two (the window of the month and the one entering from the previous month). The ratio of a small numerator to a smaller denominator gives a waiting time of about one day, which measures the gaps of the record and not the wave climate. The three series show the same value because the same hours are masked in all of them.

Summarizing, over the fifteen buoys (Tables~\ref{tab:windows15}--\ref{tab:windows25} and in Supplementary materials, not available here) the median relative error of \wavds\ is $-4\%$ on the number of accessible windows at both thresholds, $-4\%$ and $-8\%$ on the waiting time and $-9\%$ and $-16\%$ on the exceedance hours at 1.5 and 2.5~m; for CMEMS-WAV the medians are $-12\%$ and $-8\%$, $-15\%$ and $-18\%$, and $-23\%$ and $-31\%$ respectively. The error of CMEMS-WAV is thus two to four times that of \wavds\ on the medians, with a ratio of 2.5--10 in the Adriatic and at Catania and of 0.7--1.9 on the Ligurian, Tyrrhenian and Sardinian buoys exposed to long fetches. In the Adriatic and at Catania the slope of CMEMS-WAV against the buoys (0.73--0.82, Table~\ref{tab:skill}) corresponds to an underestimation of the exceedance hours by 36--53\% at 1.5~m and by 38--81\% at 2.5~m and of the waiting time by 10--32\%, i.e. to fewer and longer accessible windows and shorter waits than observed; at the same sites \wavds\ is within 12\% on the number of windows, within 8\% on the waiting time and within 23\% on the exceedance hours, Venezia at 2.5~m excepted. On the buoys exposed to long fetches the errors of the two datasets have the same sign and, at 2.5~m, the same size: both underestimate the hours above 2.5~m by 25--41\% at La Spezia, Alghero and Cetraro. The errors of the products are larger than those of $H_s$ for both datasets, as expected for thresholds that lie above the 75th percentile of the $H_s$ distribution at all buoys. The difference between the two datasets is larger on the products than on $H_s$ in the Adriatic and at Catania, and of the same order elsewhere. The sensitivity tests for $D$=12 and 48 h (Supplementary materials, not available here) confirm the qualitative result obtained for $D=24$ h: the median error of CMEMS-WAV remains at least twice that of \wavds\ for all products and thresholds.

\section{Discussion and Conclusion}\label{sec:discuss}
This study presented \atmds\ and \wavds, a 50-year (1975--2024) hourly wind and wave hindcast of the Mediterranean Sea obtained by dynamical downscaling of ERA5 with a convection-permitting atmospheric chain (in its inner grid) and an unstructured-mesh wave model. The discussion is organized around the three questions posed in the Introduction: (i) how well \wavds reproduces Hs relative to the benchmark represented by the Copernicus Marine reanalysis, (ii) how errors propagate into weather-window and exceedance products \citep{noguera2010equimar,walker2013weather}, and (iii) where these differences are large enough to matter for marine operational planning.

Based on $H_s$ alone, \wavds\ and CMEMS-WAV could be used interchangeably over most of the basin. Against twenty-two years of altimetry both are unbiased (slopes of 0.99 and 1.01, 99th-percentile ratios of 0.99 and 1.02; Table~\ref{tab:alt}). The benchmark has the lower scatter index in every sub-region, as expected from a system that assimilates the same altimeter observations \citep{ravdas2018implementation}. At the fifteen RON buoys the correlations differ by 0.01--0.03 and the scatter indices by 0.01 on average (Table~\ref{tab:skill}). The downscaled dataset is closer to the buoys in a limited set of places: the four Adriatic buoys, where the slope against the observations rises from 0.73--0.82 to 0.89--0.97 and the altimeter confirms the gain over the basin (0.98 against 0.94), Catania (0.79 to 0.97) and, to a lesser extent, Civitavecchia (0.89 to 0.92). \wavds is equal to or marginally worse than the benchmark at La Spezia, Alghero, Ponza and Palermo, where both underestimate the 99th percentile by about 15\%, and it overestimates in the Alboran Sea. We claim that the Alboran error is a boundary effect of the experimental design (see Figure \ref{fig:map}), confined to the sub-region adjacent to the Strait of Gibraltar. 

Our results place \wavds\ within the range of the Mediterranean hindcasts of the last decade. The underestimation of the Adriatic sea states by ERA5-forced wave models is a known feature: \citet{barbariol2021wind} found the worst skill of their 40-year WW3 climatology in the Adriatic and attributed it to the resolution of the ERA5 wind in a narrow basin. The gain brought by a regional atmospheric downscaling is also known in principle: \citet{menendez2014seawind} showed it for the Mediterranean sea winds at 15--30~km, \citet{mentaschi2015performance} that the skill of WW3 in the basin is controlled by the wind forcing more than by the source terms, and \citet{vannucchi2021dynamical} that the convection-permitting step improves winds and waves in the coastal strip of the Ligurian and Tyrrhenian seas. What the present validation adds is the extension of this comparison to the whole Italian coastline and to 35 years of buoy data, and the result that, in terms of $H_s$, the gain of the downscaling is regional and modest: a few hundredths of slope on average, a few tenths in the Adriatic. However, we acknowledge that the added value cannot be attributed to the atmospheric downscaling alone. As outlined in Section~\ref{subsec:cmems}, \wavds\ and CMEMS-WAV differ in wave model, data assimilation, bathymetry and boundary treatment as well as in atmospheric forcing, so that the
  comparison quantifies the difference between the two modelling chains rather than the effect of the downscaling step.

The picture changes when considering the products built on model data. Over the fifteen buoys the median error of CMEMS-WAV on the number of accessible windows, the waiting time and the exceedance hours is two to four times that of \wavds, and the ratio reaches 2.5--10 in the Adriatic and at Catania; and this is the central result of the study. To our knowledge, the buoy-based product validation of Section~\ref{subsec:val_ope_pro} is the first for the Mediterranean, and the first to compare a downscaled and an assimilating hindcast at this level. However, we acknowledge that lower skills, or in some case a degradation of the performance, are found on the buoys exposed to long fetches (Section~\ref{subsec:val_ope_pro}). Two mechanisms explain our findings: first the position of the operational thresholds in the distribution (1.5 and 2.5~m) lie above the 75th percentile of $H_s$ at all the Italian buoys, where the probability density falls off rapidly, so that a multiplicative underestimation of 20--25\% of the sea states, as that of CMEMS-WAV in the Adriatic, removes 40--80\% of the hours above 2.5~m while leaving the bulk of the distribution, and hence the accessible hours, almost unchanged. The second mechanism is persistence: windows and waiting times are counted on the continuity of the series \citep{graham1982persistence,walker2013weather}. If the storm peaks are underestimated the exceedance episodes tend to disappear and the series shows fewer and longer accessible windows and shorter waits than the buoy, which is the sign of the errors in Tables~\ref{tab:windows15}--\ref{tab:windows25}. More specifically, in the Adriatic the sea state is generated on short fetches by winds channelled by the Apennines, the Alps and the Dinaric Alps, bora and sirocco, whose jets and coastal gradients the 2.5-km MOLOCH grid resolves and the 0.25$^\circ$ ERA5 grid smooths \citep{vannucchi2021dynamical}. The assimilation of altimeter data in CMEMS-WAV constrains the open sea, where the altimeter samples are, and not the coastal buoys, where the two datasets differ most. In the Adriatic sea the products of the benchmark describe a sea calmer than the measured one: at Ortona in December the measured 38~h with $H_s \ge 2.5$~m become 15~h in CMEMS-WAV and 28~h in \wavds, and the annual waiting time between 24-h windows under 1.5~m is shortened by a third. On the coasts exposed to the long fetches of the libeccio and of the mistral, La Spezia, Alghero, Cetraro, Ponza and Palermo, the two datasets share the underestimation of the storm peaks and, at 2.5~m, the errors on the products have the same sign and the same size (both provide an error approximately 25--40\% of the hours above 2.5~m at La Spezia, Alghero and Cetraro). The error is thus common to two chains that have ERA5 in common and is not recovered by the fine mesh along the coast: it is generated offshore, either in the large-scale forcing of these storms or in the growth of the waves over several hundred kilometers of fetch in the wave model, where the default source terms are known to require recalibration in the Mediterranean \citep{mentaschi2015performance}. Catania does not fit this scheme and deserves a comment. Its storms also arrive after a long fetch, from the east and south-east across the Ionian Sea, yet \wavds\ is 2.5--3.5 times closer to the buoy than the benchmark. A working hypothesis, which the present data cannot test, is that the difference lies in the nature of the flow: the westerly storms of La Spezia or Alghero belong to the eastward-moving synoptic systems that dominate the Mediterranean and whose wind fields are large and well represented in ERA5, whereas the easterly flow over the Ionian coast of Sicily is sporadic and tied to cyclones that stall or move westward over the central Mediterranean, with compact wind fields that a 0.25$^\circ$ reanalysis smooths and a convection-permitting downscaling can recover, as it does in the Adriatic. A wind validation by weather type and a directional analysis of the wave errors at Catania and Crotone, which share the Ionian storms but not the skill of the benchmark, are needed to confirm or reject it. The overestimation in the Alboran Sea, finally, has the opposite sign to the one that the missing Atlantic swell would produce and points to the 7-km BOLAM wind in the Strait of Gibraltar.

The results of Section~\ref{subsec:val_ope_pro} deserve few statements about the limits. First, the amplification acts on both datasets: the median error of \wavds\ on the exceedance hours grows from $-9\%$ at 1.5~m to $-16\%$ at 2.5~m, and at Venezia, where the buoy records 76~h per year above 2.5~m, it reaches $-38\%$. Second, the products have been validated at coastal buoys only. The equivalence of the two datasets against the altimeter concerns $H_s$ offshore and says nothing about the products there, and the correction factors of Tables~\ref{tab:windows15}--\ref{tab:windows25} are those of the buoy sites, not of the basins. 
Third, the values reported in Tables~\ref{tab:windows15}--\ref{tab:windows25} are relative errors with sign (see Equation \ref{eq:prod_err}) and thus differences of opposite sign between calendar months can
compensate within the annual mean. However, we retain the relative error as the primary metric because the bias keeps the sign, which is itself operational information: a negative error means that the model offers  fewer windows, shorter waits and fewer hours above the threshold than the buoy, i.e. a calmer sea than the measured one. Further, we tested the product comparison for two thresholds only: 1.5 and 2.5 m. The two thresholds were selected to sample two operationally distinct sectors of the wave-height distribution, with 2.5 m lying in the upper tail and therefore providing a stringent test of error amplification.

For the planning of weather-sensitive operations in the Italian seas, where the pipeline of floating offshore wind projects is concentrated in the Strait of Sicily, off Sardinia and in the Ionian Sea \citep{serri2024floating,soukissian2017marine,ferrari2020optimized}, the results about the products translate into indications. In the Adriatic and at the Ionian coast of Sicily, schedules and weather allowances built on a global-forced reanalysis should be revised with the downscaled products, bearing in mind that the correction factors measured at the buoys are not transferable as such to other points. On the coasts exposed to the libeccio and the mistral, the products of \wavds\ are a lower bound of the downtime and operations with high thresholds should carry an explicit margin until the forcing of the long-fetch storms is understood. Generally, the validation is itself part of the service and the per-site and per-threshold errors of Section~\ref{subsec:val_ope_pro} should be delivered with the tables, and the 50-year length of \wavds, whose skill does not drift over 1989--2023 (Supplementary materials, not available here), allows the products to be computed for sub-periods and to be given to the planner as a range and not only as a mean.

The validated products are the first element of a service, and further developments follow from the limits identified here and from the needs of the users. The wind validation against scatterometer data and offshore platforms will establish whether the underestimation of the western storms and the overestimation in the Alboran Sea originate in the forcing or in the wave model, and will decide between a recalibration of the source terms, as in \citet{mentaschi2015performance}, and a revision of the driving winds. The products will be extended to the wind, which \wavds\ stores at every node, to combined wind--wave thresholds and to constraints on period and direction, which matter for marine operations \citep{gintautas2017improved,martini2017accessibility}. The point products will be complemented by the climatology that the 50-year record allows and that the recent literature has drawn from shorter or coarser hindcasts \citep{barbariol2021wind,elshinnawy2023changing,deleo2024trends}: mean and 99th-percentile fields of wind and wave height, their trends, and, for any point of interest, the empirical distributions and the directional roses of wind and waves. The use cases developed with end-users define the thresholds, durations and sites for which the products are published, and the chain will be run forward every year so that the climatology and the tables remain updated.

In conclusion, a 50-year convection-permitting wind and wave hindcast of the Mediterranean Sea has been validated against fifteen Italian wave buoys, twenty-two years of altimetry and the Copernicus wave reanalysis, and used to build the weather-window and exceedance products on which the planning of marine operations relies. On wave height the two datasets are equivalent at the basin scale and differ by a few tenths of slope in the Adriatic and at the Ionian coast of Sicily; on the products the error of the assimilating reanalysis is two to four times that of the downscaled hindcast over the fifteen buoys and up to ten times in the Adriatic, because thresholds and persistence amplify the $H_s$ errors of any hindcast. Validating the products, rather than only the underlying wave heights, is a necessary step toward turning a hindcast into a trustworthy marine climate service.


\section*{Author Contributions}
Contributor Role Taxonomy (CRediT): VC Conceptualization, Data curation, Formal analysis, Investigation, Methodology, Project administration, Resources Software, Validation, Visualization, Writing – original draft, Writing – review \& editing. ST Conceptualization, Data curation, Methodology, Resources Software, Writing – review \& editing. CB Conceptualization, Project administration, Writing – review \& editing.

All authors contributed to manuscript revision, read, and approved the submitted version.


\section*{Acknowledgments}
The Copernicus Climate Change Service is acknowledged for providing ERA5 data.
ISAC/CNR owns the intellectual property rights on the BOLAM and MOLOCH models. Their use in the present study is authorised as part of the scientific agreement among the ISAC/CNR, ARPAL, ISPRA and LaMMA institutes.
Acknowledgement is made for the use of ECMWF’s computing and archive facilities within the framework of the SPITBRAN Special Project, used for the production of the \atmds\ dataset.
The Italian Institute for Environmental Protection and Research (ISPRA) is acknowledged for the RON wave buoy data, and the Copernicus Marine Service for the Mediterranean wave reanalysis and the along-track altimeter product.



\section*{Data Availability Statement}
The hourly \atmds\ and \wavds\ series at the fifteen RON sites and the extracted CMEMS-WAV pairs used for the validation and for the products are available at \href{https://doi.org/10.5281/zenodo.23508545}{https://doi.org/10.5281/zenodo.23508545}. The RON data are distributed by ISPRA (\href{https://dati.isprambiente.it}{https://dati.isprambiente.it}), the CMEMS-WAV reanalysis  (MEDSEA\_MULTIYEAR\_WAV\_006\_012) and the altimeter product (WAVE\_GLO\_PHY\_SWH\_L3\_MY\_014\_005) by the Copernicus Marine Service. The \atmds\ and \wavds\ hourly wind and $H_s$ data are available from the authors on request.

\bibliographystyle{unsrtnat}
\bibliography{biblio_valcap}

\end{document}